\documentclass[twocolumn,aps,pra,longbibliography,superscriptaddress,nofootinbib,10pt]{revtex4-1}
\usepackage[latin1,utf8]{inputenc}
\usepackage[english]{babel}
\usepackage{graphicx,dcolumn,bm}
\usepackage{subfigure}
\usepackage{mathrsfs} 
\usepackage{braket}
\usepackage{multirow}
\usepackage{array}
\usepackage{arydshln}
\usepackage{color}
\usepackage[colorlinks,linkcolor=blue,citecolor=blue,hyperindex]{hyperref}
\usepackage{amsfonts}
\usepackage{amssymb}
\usepackage{amsmath}
\usepackage{latexsym}
\usepackage{simplewick}
\usepackage{epstopdf}
\usepackage{multirow}
\usepackage{float}
\usepackage[table]{xcolor}
\usepackage{multibib}
\usepackage{mathrsfs}
\usepackage[sans]{dsfont}

\usepackage[normalem]{ulem}

\usepackage{orcidlink}

\usepackage[mathscr]{eucal}

\usepackage[normalem]{ulem}
\usepackage{epsfig}
\definecolor{Blue}{rgb}{0.0,0.0,1}
\definecolor{Red}{rgb}{1,0.0,0.0}
\definecolor{Green}{rgb}{0,0.5,0.0}
\usepackage{tikz}
\usetikzlibrary{decorations.pathmorphing}
\usetikzlibrary{arrows}
\usetikzlibrary{intersections,shapes.arrows}
\usetikzlibrary{calc}
\usetikzlibrary{quotes,angles}
\usepackage{nicefrac}
\usepackage{pgfplots}
\usepgfplotslibrary{fillbetween}
\pgfplotsset{compat=1.13,colormap={violetnew}{rgb=(0.293416, 0.0574044, 0.529412) rgb=(0.394818,0.233715,0.671945) rgb =(0.49622,0.410025,0.814477) rgb=(0.588672,0.567494,0.910066) rgb=(0.663226,0.687282,0.911765) rgb=(0.73778,0.807069,0.913465) rgb=(0.807267,0.861883,0.894034) rgb=(0.874222,0.884211,0.864039) rgb=(0.941176, 0.906538, 0.834043)}}
\usepgfplotslibrary{groupplots} % LATEX and plain TEX 
\usepgfplotslibrary[groupplots] % ConTEXt 
\usetikzlibrary{pgfplots.groupplots} % LATEX and plain TEX 
\usetikzlibrary[pgfplots.groupplots] % ConTEXt
\usepgfplotslibrary{statistics}
\usepackage{pgfplotstable}
\tikzset{jumpdot/.style={mark=*,solid},excl/.append style={jumpdot,fill=white},incl/.append style={jumpdot,fill=black}}
\begin{document}

\title{Quantum thermometry, geometric quantum speed limits, and nonlinear qubits}
\author{Lucas Lucena da Silva\,\orcidlink{0009-0008-4885-3316}}
\affiliation{Programa de P\'{o}s-Gradua\c{c}\~{a}o em F\'{i}sica, Universidade Federal do Maranh\~{a}o, Campus Universit\'{a}rio do Bacanga, 65080-805, S\~{a}o Lu\'{i}s, Maranh\~{a}o, Brazil}
\author{Diego Paiva Pires\,\orcidlink{0000-0003-4936-1969}}
\affiliation{Programa de P\'{o}s-Gradua\c{c}\~{a}o em F\'{i}sica, Universidade Federal do Maranh\~{a}o, Campus Universit\'{a}rio do Bacanga, 65080-805, S\~{a}o Lu\'{i}s, Maranh\~{a}o, Brazil}
\affiliation{Coordena\c{c}\~{a}o do Curso de F\'{i}sica -- Bacharelado, Universidade Federal do Maranh\~{a}o, Campus Universit\'{a}rio do Bacanga, 65080-805, S\~{a}o Lu\'{i}s, Maranh\~{a}o, Brazil}
\affiliation{International Center of Physics, Institute of Physics, University of Brasilia, 70910-900, Brasilia, DF, Brazil}

\begin{abstract}
We investigate the interplay between thermometric precision and geometric quantum speed limits (QSLs) in single-qubit and two-qubit systems governed by Gross-Pitaevskii-type nonlinear dynamics. Using QSL velocities associated with the quantum Fisher information, Wigner-Yanase skew information, and Kubo-Mori-Bogoliubov metrics, together with the trace speed approach, we characterize the geometric response of the system to nonlinear interactions. For single-qubit equilibrium states, we identify a temperature-dependent crossover beyond which increasing the nonlinearity no longer improves thermometric precision. In coupled two-qubit systems with $XY$ interaction, the nonlinear strength, interaction anisotropy, energy-gap mismatch, and interrogation time jointly determine the thermometric performance and dynamical speed limits. Remarkably, enhanced thermometric sensitivity does not necessarily entail faster quantum evolution, revealing a nontrivial distinction between information acquisition and dynamical speed. Our results establish nonlinear interactions as tunable parameters for controlling quantum dynamics and thermometric performance, while highlighting geometric QSLs as a complementary tool for understanding the fundamental interplay between quantum evolution and parameter estimation.
\end{abstract}

\maketitle

%%%%%%%%%%%%%%%%%%%%%%%%%%%%%%%%%%%%%%%%%%%%%%%
%%%%%%%%%%%%%%%%%%---SECTION I---%%%%%%%%%%%%%%%%%%%%%
%%%%%%%%%%%%%%%%%%%%%%%%%%%%%%%%%%%%%%%%%%%%%%%

\section{Introduction}
\label{sec:00000000001}

Quantum metrology exploits quantum resources, including coherence, entanglement, and nonlinear interactions, to enhance the precision of physical parameter estimation beyond classical strategies in suitable scenarios~\cite{Giovannetti2004,Paris2009,Giovannetti2011}. An important application of this framework is quantum thermometry, which addresses the estimation of temperature through measurements on quantum probe~\cite{DePasquale2018}. This is an inherently indirect process, as the probe acquires information about the temperature through its interaction with the system under investigation~\cite{Degen2017,10.1088/2053-2571/ab21c6}. Over the past decade, several topics in quantum thermometry have been addressed, including optimal probe design~\cite{Correa2015,PRXQuantum.2.020322}, adaptive and multiparameter estimation strategies~\cite{PhysRevLett.128.130502}, and thermometry in the nonequilibrium regime~\cite{Mehboudi2019,Jevtic2015}, to name a few. Experimental realizations have involved different physical platforms, ranging from impurities in ultracold gases~\cite{Sabin2014,Mitchison2020}, to solid-state and superconducting devices~\cite{jaeger2018second}.

Precision and time are intrinsically linked in quantum thermometry, since any realistic estimation protocol requires a finite evolution time for the probe to acquire information about the temperature. Understanding how rapidly the state of a thermometer evolves, and how this speed relates to the information it encodes about temperature, is essential for assessing the performance of finite-time thermometric protocols~\cite{Campbell2018}. In this setting, the quantum speed limit (QSL) provides a natural framework for exploring this connection, which gives the minimal time needed for a quantum system to evolve between two distinguishable states. For unitary dynamics, two seminal results are the Mandelstam-Tamm bound, which depends on the inverse of energy variance~\cite{tamm1991uncertainty,Anandan1990}, and the Margolus-Levitin bound, which scales inversely with the mean energy~\cite{MargolusLevitin1998MaximumSpeed,Levitin2009}. These bounds have since been unified and extended in several directions, which includes both closed and open quantum systems, pure and mixed states, entangled and separable states, Markovian and non-Markovian regimes~\cite{Giovannetti2003,Deffner2017,Taddei2013QSL,delCampo2013QSLopen,Deffner2013QSLnonMarkov}.
%We note that the observe that the same quantities that bound the evolution time, e.g., energy fluctuations and QFI, also control estimation sensitivity, and the interplay between thermometric precision and speed limits has been analyzed explicitly in Ref.~\cite{Campbell2018}.

Recent studies have developed a geometric formulation of QSLs based on the interplay between the geometry of the space of quantum states and a family of nonunique monotone Rimemannian metrics defined on this convex manifold~\cite{Pires_2016,Mondal2016,Campaioli2019,ghr4-d2vb}. In this framework, geometric QSLs are constructed from the family of quantum-state distinguishability measures characterized by the Morozova-\v{C}encov-Petz theorem~\cite{Morozova1991,PETZ199681,PetzSudar1996}. Among these, three metrics are of particular interest: (i) the quantum Fisher metric, defined in terms of the symmetric logarithmic derivative and distinguished by its operational connection to optimal estimation~\cite{Braunstein1994}; (ii) the Wigner-Yanase (WY) skew information metric~\cite{WignerYanase1963,Luo2003}; (iii) and the Kubo-Mori-Bogoliubov (KMB) metric, which is closely related to the quantum relative entropy~\cite{PETZ199681,GeometryofQuantumStates}. In the quantum regime, the corresponding geometric speeds need not coincide, whereas their classical counterparts are identical. We further note that measures of dynamical evolution based on trace speed provide an alternative, non-Riemannian notion of distinguishability, with a direct operational interpretation in terms of quantum-state discrimination~\cite{Deffner_2022}. 

Comparing these approaches in a physically relevant metrological setting provides a natural framework for exploring the interplay between geometric QSLs and estimation precision. Nonlinear quantum systems are particularly suitable platform for this purpose, as state-dependent generators naturally arise in effective mean-field descriptions of interacting many-body systems, most notably Bose-Einstein condensates described by the Gross-Pitaevskii equation~\cite{Gross_1961,Pitaevskii_1961,Dalfovo1999}, also being relevant in studies of quantum gates, quantum walks, and self-trapping states~\cite{PhysRevA.101.023802,arXiv:2602.21474}. Furthermore, such nonlinearities can modify the scaling of metrological sensitivity with available resources~\cite{Luis2004,Boixo_2007,Roy2008,Choi2008,Beau2017NonlinearQuantumMetrology}. Recent studies have also explored the interplay between nonlinear dynamics and QSLs, although exclusively within the trace speed framework~\cite{Deffner_2022,Deffner_2025}. However, to the best of our knowledge, the relationship between metric-dependent geometric QSLs and nonlinear dynamics in quantum thermometry remains unexplored. This motivates two central questions: (i) How do nonlinear interactions modify the geometric QSL of a quantum thermometer? (ii) How do different monotone metrics, compared with trace speed, respond to the geometric changes induced by nonlinear dynamics?

In this work, we address these questions using minimal models with Gross-Pitaevskii (GP)-type nonlinearity. We first investigate the geometric QSLs and quantum Fisher information for temperature estimation in a nonlinear two-level system. We then consider two coupled qubits, one serving as a thermometer subject to a GP potential and the other as a probe, coupled to the thermometer through an anisotropic $XY$ interaction. We evaluate the geometric QSL velocities associated with the QFI, WY, and KMB metrics, as well as the trace speed, and examine their dependence on the nonlinear strength, coupling anisotropy, and initial thermometer state. Unlike Refs.~\cite{Deffner_2025,Deffner2025GPQubits}, which focused on the trace speed dynamics in nonlinear two-qubit systems with $XX$ coupling, our analysis reveals two main results. First, for single-qubit dynamics, geometric speed outperform the trace speed irrespective of the nonlinear strength, while the latter coincides with the QFI-based geometric speed. Furthermore, for nonlinear stationary equilibrium states, the metrological advantage depends on temperature, and stronger nonlinearities do not necessarily improve estimation precision. Second, in the coupled-qubit setting, temperature precision and geometric QSL velo\-ci\-ties are jointly governed by the nonlinear strength, coupling anisotropy, and energy-gap configuration. This reveals a richer interplay of physical parameters than that reported in Refs.~\cite{Deffner_2025,Deffner2025GPQubits}, where the nonlinear strength was identified as the sole driver of enhanced thermometric precision.

The remainder of the paper is organized as follows. In Sec.~\ref{sec:00000000002}, we review the basic concepts of quantum metrology and quantum speed limits, focusing on geometric QSLs, trace speed, and the quantum Fisher information in quantum thermometry. In Sec.~\ref{sec:00000000003}, we investigate the geometric speeds of a single-qubit subject to a GP-type nonlinearity and examine the QFI of its nonlinear stationary equilibrium states. In Sec.~\ref{sec:00000000004}, we introduce a probe qubit coupled to a nonlinear thermometer with a anisotropic $XY$ interaction, and explore the interplay between thermometric precision and geometric QSLs, highlighting the trade-off between precision enhancement and the dynamical speed of the thermometer state. Finally, Sec.~\ref{sec:00000000005} presents our conclusions and perspectives. The Appendixes provide complementary analytical results: Appendix~\ref{sec:0000000000A} derives the effective Gross-Pitaevskii nonlinearity for single-qubit states using a mean-field approximation for one-dimensional spin chains with all-to-all interactions; Appendix~\ref{sec:0000000000B} presents the analytical solution of the nonlinear dynamics of two-level systems; Appendix~\ref{sec:0000000000C} discusses the analytical solution of the linear two-qubit dynamics and its relation to previous results.
 
%%%%%%%%%%%%%%%%%%%%%%%%%%%%%%%%%%%%%%%%%%%%%%%
%%%%%%%%%%%%%%%%%%---SECTION II---%%%%%%%%%%%%%%%%%%%%%
%%%%%%%%%%%%%%%%%%%%%%%%%%%%%%%%%%%%%%%%%%%%%%%

\section{Preliminaries}
\label{sec:00000000002}

Here we introduce the theoretical framework employed to investigate the interplay between thermo\-me\-tric precision and quantum dynamical speed in single-qubit and two-qubit systems. We first review the quantum-metrological framework, focusing on the quantum Fisher information as a measure of the sensitivity of quantum states to variations in the inverse temperature. We then introduce quantum speed limits as complementary figures of merit characterizing the dynamical evolution of the system.

%%%%%%%%%%%%%%%%%%%%%%%%%%%%%%%%%%%%%%%%%%%%%%%
%%%%%%%%%%%%%%%%%%---SECTION II.A---%%%%%%%%%%%%%%%%%%%%
%%%%%%%%%%%%%%%%%%%%%%%%%%%%%%%%%%%%%%%%%%%%%%%

\subsection{Information geometry}
\label{sec:00000000002A}

Let $\rho \in \mathcal{S}$ denote a density matrix defined on the convex space of quantum states $\mathcal{S} = \{\rho \in \mathcal{H}~|~\rho^{\dagger} = \rho,~\rho \geq 0,~\text{Tr}(\rho) = 1\}$, where $\mathcal{H}$ is a $d$-dimensional Hilbert space. We consider a parameter-dependent quantum state $\rho \equiv \rho(\lambda)$, where $\lambda = \{{\lambda_1},\ldots,{\lambda_M}\}$ denotes a set of $M$ parameters encoded in the state through a physical process described by a completely positive and trace preserving (CPTP) map. These parameters may represent, for instance, temperature, time, chemical potential, number of particles, or other unknown quantities to be estimated. 

The Morozova-\v{C}encov-Petz (MCP) theorem establishes a one-to-one correspondence between contractive Riemannian metrics and normalized, symmetric, operator-monotone functions $f:\mathbb{R}_{+}\rightarrow\mathbb{R}_{+}$, known as Morozova-\v{C}encov (MC) functions~\cite{PETZ199681}. These functions satisfy three properties: (i) operator monotonicity, namely, $f(A)\leq f(B)$ whenever $0 \leq A \leq B$; (ii) symmetry, $f(u)=uf(1/u)$; and (iii) normalization, $f(1) = 1$. Each admissible function $f$ uniquely determines a contractive Riemannian metric, which means that its associated geodesic distance cannot increase under a CPTP operation. 

Notably, the MCP theorem ensures that every contractive Riemannian metric assigns, up to a constant factor, the following squared infinitesimal length between two neighboring quantum states $\rho$ and $\rho + d\rho$~\cite{GeometryofQuantumStates}
\begin{equation}
\label{eq:000000000000001}
d{s^2} := {\sum_{\mu,\nu}}\,{g_{\mu\nu}^f}d{\lambda_{\mu}}d{\lambda_{\nu}} ~,
\end{equation}
where
\begin{equation}
\label{eq:000000000000002}
{g_{\mu\nu}^f} = {\sum_{j = 1}^d}\,\frac{{\partial_{\mu}}{p_j}{\partial_{\nu}}{p_j}}{p_j} + 2\,{\sum_{j < l}^d}\,{c_f}({p_j},{p_l}){({p_j} - {p_l})^2}{\mathcal{A}_{jl}^{\mu}}{\mathcal{A}_{lj}^{\nu}} ~,
\end{equation}
where ${\mathcal{A}_{jl}^{\mu}} := i\langle{j}|{\partial_{\mu}}|{l}\rangle$, and ${c_f}(x,y) := {[yf(x/y)]^{-1}}$ denoting a symmetric real valued function, satisfying (i) ${c_f}(x,y) = {c_f}(y,x)$, and (ii) ${c_f}(q{x},q{y}) = {q^{-1}}{c_f}(x,y)$~\cite{Morozova1991,PetzSudar1996}. To obtain Eq.~\eqref{eq:000000000000002}, we have employed the spectral decomposition $\rho = {\sum_{l = 1}^d}{p_l}|{l}\rangle\langle{l}|$, with $0 < {p_l} \leq 1$ and ${\sum_{l = 1}^d}{p_l} = 1$, assuming that both the eigenvalues ${p_l} \equiv {p_l}(\lambda)$ and the eigenstates $|{l}\rangle = |{l}(\lambda)\rangle$ depend on the set of parameters $\lambda$.

\begin{figure}[!t]
\begin{center}
\includegraphics[scale = 1.0]{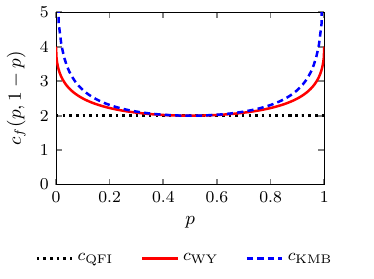}
\caption{(Color online) Morozova-\v{C}encov (MC) function, ${c_f}(p, 1 - p)$, as function of the parameter $p$, with $0 \leq p \leq 1$, which characterizes the spectrum $\{p, 1 - p\}$ of a single qubit state. The curves correspond to the MC functions associated with the quantum Fisher information metric, ${c_{\text{QFI}}}(p, 1 - p)$ (black dotted line), Wigner-Yanase skew-information metric, ${c_{\text{WY}}}(p, 1 - p)$ (red solid line), and the Kubo-Mori-Bogoliubov information metric, ${c_{\text{KM}}}(p, 1 - p)$ (blue dashed line).}
\label{fig:FIG0001}
\end{center}
\end{figure}

Importantly, different MC functions induce distinct geometric structures, even when applied to the same quantum-state trajectory. In this work, we focus on three metrics: (i) the quantum Fisher information (QFI); (ii) Wigner-Yanase (WY) skew information~\cite{WYmetric}; and (iii) Kubo-Mori-Bogoliubov (KMB) metrics, whose corresponding MC functions are listed in Table~\ref{tab:TABLE01}. In Fig.~\ref{fig:FIG0001}, we plot the real-valued function ${c_f}(p, 1 - p)$ associated with the QFI metric, ${c_{\text{QFI}}}$, WY metric, ${c_{\text{WY}}}$, and the KMB metric, ${c_{\text{KMB}}}$, as functions of the eigenvalues $p$ and $1 - p$ of a single-qubit state, with $0 \leq p \leq 1$. In the following, we briefly explore the implications of this framework for quantum thermometry and quantum speed limits.

%%%%%%%%%%%%%%%%%%%%%%%%%%%%%%%%%%%%%%%%%%%%%%%
%%%%%%%%%%%%%%%%%%%%%%%%%%%%%%%%%%%%%%%%%%%%%%%
%%%%%%%%%%%%%%%%%%%%%%%%%%%%%%%%%%%%%%%%%%%%%%%
\begin{table}[!t]
\caption{Morozova-\v{C}encov functions $f(x/y)$ and ${c_f}(x,y) = {[yf(x/y)]^{-1}}$ associated with the following monotone Riemannian information metrics: (i) quantum Fisher information (QFI); (ii) Wigner-Yanase skew information (WY); and (iii) and Kubo-Mori-Bogoliubov (KMB).}
\begin{center}
\begin{tabular}{ccc}
\hline\hline
Metric & $f(x/y)$ & ${c_f}(x,y)$ \\
\hline
QFI & $\frac{x + y}{2y}$ & $\frac{2}{x + y}$ \\ 
WY & $\frac{(\sqrt{x} + \sqrt{y})^2}{4y}$ & $\frac{4}{(\sqrt{x} + \sqrt{y})^2}$ \\ 
KMB & $\frac{x - y}{y(\ln{x} - \ln{y})}$ & $\frac{\ln{x} - \ln{y}}{x - y}$ \\
\hline\hline
\end{tabular}
\label{tab:TABLE01}
\end{center}
\end{table}
%%%%%%%%%%%%%%%%%%%%%%%%%%%%%%%%%%%%%%%%%%%%%%%
%%%%%%%%%%%%%%%%%%%%%%%%%%%%%%%%%%%%%%%%%%%%%%%
%%%%%%%%%%%%%%%%%%%%%%%%%%%%%%%%%%%%%%%%%%%%%%%

%%%%%%%%%%%%%%%%%%%%%%%%%
%%%%%%%%%%%%%%%%%%%%%%%%%
%%%%%%%%%%%%%%%%%%%%%%%%%
%%%%%%%%%%%%%%%%%%%%%%%%%
%%%%%%%%%%%%%%%%%%%%%%%%%
%%%%%%%%%%%%%%%%%%%%%%%%% 

%%%%%%%%%%%%%%%%%%%%%%%%%%%%%%%%%%%%%%%%%%%%%%%
%%%%%%%%%%%%%%%%%%---SECTION II.B---%%%%%%%%%%%%%%%%%%%%
%%%%%%%%%%%%%%%%%%%%%%%%%%%%%%%%%%%%%%%%%%%%%%%

\subsection{Quantum thermometry}
\label{sec:00000000002B}

Quantum thermometry concerns the estimation of a system's temperature through measurements performed on a quantum probe. This task becomes particularly challenging as thermal control and sensing enter regimes where quantum effects play a non-negligible role~\cite{DePasquale2018,Mehboudi2019,Giovannetti2011,Degen2017}. For a given temperature-dependent probe state, the uncertainty $\delta{T}$ in estimating the sample temperature $T$ is bounded by the quantum Cram\'er-Rao inequality~\cite{Helstrom1976,Holevo1982,Braunstein1994,Paris2009,Toth2014}, $\delta{T} \geq 1/\sqrt{N{\mathcal{F}_{TT}}}$, where ${\mathcal{F}_{TT}} = \text{Tr}\left(\rho{L_T^2}\right)$ is the quantum Fisher information (QFI), $L_T$ is the symmetric logarithmic derivative, implicitly defined by ${\partial_T}\rho = (1/2)(\rho{L_T} + {L_T}\rho)$, and $N$ is the number of independent repetitions of the estimation protocol~\cite{Helstrom1976,Braunstein1994,Stace2010}. The QFI can be obtained by evaluating the contractive Riemannian metric in Eq.~\eqref{eq:000000000000002} for the parameter $T$, with the MC function corresponding to the QFI metric [see Table~\ref{tab:TABLE01}], i.e.,
\begin{align}
\label{eq:000000000000003}
{\mathcal{F}_{TT}} &:= {g^{\text{QFI}}_{TT}} \nonumber\\
&= {\sum_{j = 1}^d}\,\frac{({\partial_T}{p_j})^2}{p_j} + 4\,{\sum_{j < l}^d}\,\frac{({p_j} - {p_l})^2}{{p_j} + {p_l}} {|\langle{j}|{\partial_T}|{l}\rangle|^2} ~,
\end{align}
where we assume $0 < {p_j} \leq 1$. This expression makes explicit that the QFI captures the temperature dependence of both the eigenvalues and eigenvectors of the probe state~\cite{Braunstein1994}. The first contribution coincides with the classical Fisher information of the eigenvalue distribution, whereas the second arises entirely from the temperature dependence of the eigenbasis. The Cram\'{e}r-Rao bound has consequently motivated the search for optimal probes~\cite{Potts2019,Hovhannisyan2018,Ragy2016,Liu_2019}, as well as for strategies exploiting strong probe-sample coupling~\cite{Correa2017}, dephasing impurities~\cite{Mitchison2020}, and polarons in Bose-Einstein condensates~\cite{Mehboudi2019PRL}, to name a few.

Consider now a time-dependent single-qubit state  $\rho(t) = (1/2)(\mathbb{I} + \vec{\alpha}(t)\cdot\vec{\sigma})$, where $\vec{\alpha}(t) = ({\alpha_x}(t),{\alpha_y}(t),{\alpha_z}(t))$ is the Bloch vector, whose components are assumed to depend on temperature, and $\vec{\sigma} = ({\sigma_x},{\sigma_y},{\sigma_z})$ is the vector of Pauli matrices. The corresponding eigenvalues are
\begin{equation}
\label{eq:000000000000004}
{p_{\pm}}(t) = \frac{1}{2}(1 \pm \|\vec{\alpha}(t)\|) ~,
\end{equation}
where $\|\vec{\alpha}(t)\| = \sqrt{{\sum_{l = x,y,z}} \, {\alpha^2_l}(t)}$ is the Euclidian norm of the Bloch vector, while the associated eigenvectors read
\begin{equation}
\label{eq:000000000000005}
|{\psi_{\pm}}(t)\rangle = \frac{({\alpha_z}(t) \pm {\|\vec{\alpha}(t)\|})|0\rangle + ({\alpha_x}(t) + i{\alpha_y}(t))|1\rangle}{\sqrt{2{\|\vec{\alpha}(t)\|}({\|\vec{\alpha}(t)\|} \pm {\alpha_z}(t))}} ~.
\end{equation}
In this case, Eq.~\eqref{eq:000000000000003} reduces to the closed form~\cite{Zhong2013,Liu_2019}
\begin{equation}
\label{eq:000000000000006}
{\mathcal{F}_{TT}}(t) = {\|{\partial_T}\vec{\alpha}(t)\|^2} + \frac{(\vec{\alpha}(t)\cdot{\partial_T}\vec{\alpha}(t))^2}{1 - {\|\vec{\alpha}(t)\|^2}} ~,
\end{equation}
valid for $0 \leq \|\vec{\alpha}(t)\| < 1$. The first term quantifies for the sensitivity of the Bloch vector to temperature variations, while the second captures changes in its magnitude and therefore in the purity of the reduced state. For pure states, the latter contribution is omitted. In the following, we focus on the thermometric quantities ${\mathcal{F}_{TT}}(t)$ and ${\mathcal{F}_{\beta\beta}}(t) = {k_B^2}{T^4}{\mathcal{F}_{TT}}(t)$, where $\beta = 1/({k_B}T)$.

%%%%%%%%%%%%%%%%%%%%%%%%%%%%%%%%%%%%%%%%%%%%%%%
%%%%%%%%%%%%%%%%%%---SECTION II.C---%%%%%%%%%%%%%%%%%%%%
%%%%%%%%%%%%%%%%%%%%%%%%%%%%%%%%%%%%%%%%%%%%%%%

\subsection{Quantum speed limits}
\label{sec:00000000002C}

Although the QFI provides a fundamental measure of precision attainable in temperature estimation, it does not quantify how rapidly the state evolves. This dynamical aspect becomes particularly relevant when measurements must be performed within a finite time. To characterize it, we introduce complementary measures of quantum evolution speed based on contractive Riemannian metrics~\cite{PETZ199681}, as well as the trace distance. These measures provide the basis for generalized geometric formulations of quantum speed limits~\cite{Taddei2013QSL,delCampo2013QSLopen,Deffner2013QSLnonMarkov,ghr4-d2vb,PhysRevA.97.022109,Deffner2017}, enabling us to investigate the dynamical properties of thermometric processes alongside their estimation precision.

Quantum speed limits constrain the minimum time required for a quantum system to evolve between distinguishable states, thereby establishing fundamental bounds on the timescales of quantum dynamics. The earliest bounds are the Mandelstam-Tamm (MT) and Margolus-Levitin (ML) relations. For a pure state undergoing unitary evolution, the MT bound related the minimum orthogonalization time to the energy uncertainty $\Delta{E}$ through $\tau_{MT}:=\pi \hbar/(2\Delta E)$~\cite{tamm1991uncertainty}. The ML bound, in turn, relates this time to the mean energy $E = \langle{H}\rangle$ above the ground-state energy $E_0$ of the Hamiltonian $H$, yielding $\tau_{ML}:=\pi \hbar/[2(E-E_{0})]$~\cite{MargolusLevitin1998MaximumSpeed}. These complementary bounds combine into the unified expression $\tau_{QSL}:=\max\{\tau_{MT},\tau_{ML}\}$, established by Levitin and Toffoli~\cite{Levitin2009}. Although originally formulated for unitary evolution and orthogonalization, the QSL framework has since been extended to more general dynamical settings and distinguishability measures.

QSLs have found applications in several contexts, including the study of entropy production in finite-temperature quantum processes~\cite{campo2014more}, with implications for the analysis and optimization of quantum heat engines. In quantum metrology, they are also closely connected to Fisher information and the Cramér-Rao bound, providing a way to relate the distinguishability of parameter-dependent states to the time required for their evolution~\cite{frowis2012kind}. More recently, QSLs based on different notions of quantum-state distinguishability, including entropic and information-geometric quantities, have been investigated~\cite{ghr4-d2vb}. These developments highlight that the speed assigned to a quantum evolution is not unique and depends on the geometric or statistical measure used to quantify changes in the state.

%%%%%%%%%%%%%%%%%%%%%%%%%%%%%%%%%%%%%%%%%%%%%%%
%%%%%%%%%%%%%%%%%---SECTION II.C.1---%%%%%%%%%%%%%%%%%%%%
%%%%%%%%%%%%%%%%%%%%%%%%%%%%%%%%%%%%%%%%%%%%%%%

\subsubsection{Geometric quantum speed limits}
\label{sec:00000000002C01}

The family of geometric QSLs follows from Eq.~\eqref{eq:000000000000002} by treating time as the physical parameter encoded into the probe state. The QSL velocity associated with a given contractive Riemannian metric is defined as~\cite{Pires_2016}
\begin{align}
\label{eq:000000000000007}
&{v_\text{QSL}^f}(t) := \sqrt{\frac{1}{4}{g_{tt}^f}} \nonumber\\
&= \sqrt{\frac{1}{4}{\sum_{j = 1}^d}\,\frac{({\partial_t}{p_j})^2}{p_j} + \frac{1}{2}{\sum_{j < l}^d}\,{c_f}({p_j},{p_l}){({p_j} - {p_l})^2} {|\langle{j}|{\partial_t}|{l}\rangle|^2}} ~.
\end{align}
For time-dependent single-qubit states, using Eqs.~\eqref{eq:000000000000004} and~\eqref{eq:000000000000005}, we find that the QSL velocity takes the form
\begin{equation}
\label{eq:000000000000008}
{v_{\text{QSL}}^{f}}(t) = \sqrt{\mathcal{C}(t) + {\mathcal{Q}^f}(t)} ~,
\end{equation}
with
\begin{equation}
\label{eq:000000000000009}
\mathcal{C}(t) = \frac{(\vec{\alpha}(t)\cdot\dot{\vec{\alpha}}(t))^2}{4{\|\vec{\alpha}(t)\|^2}\left(1 - {\|\vec{\alpha}(t)\|^2}\right)} ~,
\end{equation}
and
\begin{equation}
\label{eq:000000000000010}
{\mathcal{Q}^f}(t) = {c_f}({p_+}(t),{p_-}(t))\frac{{\|\vec{\alpha}(t)\times\dot{\vec{\alpha}}(t)\|^2}}{8{\|\vec{\alpha}(t)\|^2}} ~.
\end{equation}
The metric-dependent coefficient $c_f$ is given by (i) ${c^{\text{QFI}}}({p_+}(t),{p_-}(t)) = 2$ for the quantum Fisher information metric, (ii) ${c^{\text{WY}}}({p_+}(t),{p_-}(t)) = 4/(1 + \sqrt{1 - {\|\vec{\alpha}(t)\|^2}})$ for the Wigner-Yanase skew information metric, and (iii) ${c^{\text{KMB}}}({p_+}(t),{p_-}(t)) = (1/\|\vec{\alpha}(t)\|)\ln[(1 + \|\vec{\alpha}(t)\|)/(1 - \|\vec{\alpha}(t)\|)]$ for the Kubo-Mori-Bogoliubov me\-tric. The contribution $\mathcal{C}(t)$ quantifies changes in the spectrum of the instantaneous state, whereas ${\mathcal{Q}^f}(t)$ captures the contribution arising from the evolution of its eigenstates. Equation~\eqref{eq:000000000000008} is well defined for full-rank states, $\rho(t) > 0$. When zero eigenvalues are present, the metric must instead be treated on the support of $\rho(t)$. The dependence of ${\mathcal{Q}^f}(t)$ on the MC function gives rise to a family of geometric speeds, allowing different contractive metrics to characterize the same quantum evolution.

%%%%%%%%%%%%%%%%%%%%%%%%%%%%%%%%%%%%%%%%%%%%%%%
%%%%%%%%%%%%%%%%%---SECTION II.C.2---%%%%%%%%%%%%%%%%%%%%
%%%%%%%%%%%%%%%%%%%%%%%%%%%%%%%%%%%%%%%%%%%%%%%

\subsubsection{Trace speed}
\label{sec:00000000002C02}

The dynamical evolution of quantum states can also be characterized by a QSL based on the trace distance, $D(x,y) = (1/2){\|x - y\|_1}$, where ${\|x\|_1} = \text{Tr}(\sqrt{{x^{\dagger}}x})$ is the Schatten $1$-norm~\cite{NIELSEN_CHUANG}. For normalized density operators ${\rho_1}, {\rho_2}, {\rho_3} \in \mathcal{S}$, the trace distance satisfies the properties: (i) non-negativity, $D({\rho_1},{\rho_2}) \geq 0$, with equality if and only if ${\rho_1} = {\rho_2}$; (ii) symmetry, $D({\rho_1},{\rho_2}) = D({\rho_2},{\rho_1})$; (iii) the triangle inequality, $D({\rho_1},{\rho_3}) \leq D({\rho_1},{\rho_2}) + D({\rho_2},{\rho_3})$; (iv) unitary invariance, $D(V{\rho_1}{V^{\dagger}},V{\rho_2}{V^{\dagger}}) = D({\rho_1},{\rho_2})$, for any unitary operator ${V^{\dagger}} = {V^{-1}}$; and (v) contractivity under quantum channels, $D(\mathcal{E}({\rho_1}),\mathcal{E}({\rho_2})) \leq D({\rho_1},{\rho_2})$, for any CPTP map $\mathcal{E}(\bullet)$~\cite{GeometryofQuantumStates}. Moreover, the trace distance is bounded as $0 \leq D({\rho_1},{\rho_2}) \leq 1$, with the upper bound attained if and only if the states have orthogonal supports. 

For an infinitesimal evolution from time-dependent states $\rho(t)$ and $\rho(t + dt) \approx \rho(t) + d\rho(t)$, the trace distance defines an instantaneous speed through
\begin{equation}
\label{eq:000000000000011}
{v_{\text{QSL}}^{\text{TS}}}(t) := \frac{1}{2}{\left\|\frac{d}{dt}\rho(t)\right\|_1} ~,
\end{equation}
which bounds the instantaneous rate of change of distinguishability~\cite{Deffner_2017,PhysRevA.97.022109,NewJPhys_21_013006_2019,PhysRevLett.126.010601,NewJPhys_24_095004_2022,PhysLettA_534_130250_2025}. For a time-dependent single-qubit state $\rho(t) = (1/2)(\mathbb{I} + \vec{\alpha}(t)\cdot\vec{\sigma})$, this expression reduces to
\begin{equation}
\label{eq:000000000000012}
{v_{\text{QSL}}^{\text{TS}}}(t) = \frac{1}{2}\sqrt{{\sum_{j = x,y,z}}\,{\dot{\alpha}^2_j}(t)} ~.
\end{equation}
In this setting, the trace speed is entirely determined by the magnitude of the Bloch-vector velocity.

%%%%%%%%%%%%%%%%%%%%%%%%%%%%%%%%%%%%%%%%%%%%%%%
%%%%%%%%%%%%%%%%%%---SECTION III---%%%%%%%%%%%%%%%%%%%%
%%%%%%%%%%%%%%%%%%%%%%%%%%%%%%%%%%%%%%%%%%%%%%%

\section{Nonlinear single-qubit dynamics}
\label{sec:00000000003}

Let $\mathcal{H} = {\mathbb{C}^2}$ denote the two-dimensional Hilbert space of a two-level system described by the Landau-Zener Hamiltonian~\cite{IVAKHNENKO20231}
\begin{equation}
\label{eq:000000000000013}
{H_{\text{LZ}}} = J{\sigma_x} + \Delta{\sigma_z} ~,
\end{equation}
where $J \in {\mathbb{R}^+}\setminus\{0\}$ denotes the coupling strength between the two bare states $|0\rangle$ and $|1\rangle$, while $\Delta \in {\mathbb{R}^+}$ represents their detuning, with ${\sigma_z}|{\ell}\rangle = {(-1)^{\ell}}|{\ell}\rangle$, for $\ell \in \{0,1\}$. This Hamiltonian exhibits an energy spectrum $\pm \sqrt{{J^2} + {\Delta^2}}$, related to the eigenstates $|\pm\rangle = \pm\cos(\pi/4 \mp \varphi)|0\rangle + \sin(\pi/4 \mp \varphi)|1\rangle$, with $\tan(2\varphi) = \Delta/J$, and $\varphi \in [0,\pi/4]$. The system is brought into contact with a large thermal reservoir at a finite temperature $T$ and allowed to equilibrate. Hence, at time $t = 0$, its initial state is given by the Gibbs thermal state, $\rho(0) = {e^{-\beta{H_{\text{LZ}}}}}/Z$, where $Z = \text{Tr}({e^{-\beta{H_{\text{LZ}}}}})$ is the partition function, $\beta = 1/({k_B}T)$, and $k_B$ denotes the Boltzmann constant. For $t > 0$, the system is driven by a time-dependent nonlinear potential $K(t)$, whose matrix ele\-ments are defined as~\cite{PhysRevA.93.022314,Deffner_2025}
\begin{equation}
\label{eq:000000000000014}
\langle{x}|(K|{y}\rangle) = g(|\langle{x}|{y}\rangle|)\langle{x}|{y}\rangle ~. 
\end{equation}
Here, $g(\bullet)$ is a function that characterizes the nonlinear dependence on the overlap between the states $|{x}\rangle,|{y}\rangle \in \mathcal{H}$. Motivated by the Gross-Pitaevskii des\-crip\-tion of Bose-Einstein condensates, we consider the specific nonlinear function $g(u) = \kappa{u^2}$, where $\kappa \in \mathbb{R}$ controls the strength and sign (i.e., attractive or repulsive) of the nonlinear contribution~\cite{PhysRevA.93.022314,Gross_1961,Pitaevskii_1961}. Throughout this work, we adpot units in which $\hbar = 1$. In this setting, the system evolves according to the effective nonlinear von Neumann equation as follows
\begin{equation}
\label{eq:000000000000015}
\frac{\partial}{\partial{t}}\rho(t) = -i[{H_{\text{LZ}}} + K(t),\rho(t)] ~,
\end{equation}
where $\rho(t) = (1/2)(\mathbb{I} + \vec{\alpha}(t)\cdot\vec{\sigma})$ denotes the instantaneous state of the two-level system. In turn, the nonlinear contribution $K(t)$ can be shown to be diagonal matrix in the computational basis and to take the form
\begin{equation}
\label{eq:000000000000016}
K(t) = \frac{\kappa}{2}{\sum_{\ell = 0,1}} \, \left(1 + {(-1)^{\ell}}{\alpha_z}(t)\right)|{\ell}\rangle\langle{\ell}| ~,
\end{equation}
where ${\alpha_z}(t)$ denotes the $z$-component of the Bloch vector of the instantaneous state of the two-level system. Further details about Eq.~\eqref{eq:000000000000016} are provided in Appendix~\ref{sec:0000000000A}.
%%%%%%%%%%%%%%%%%%%%%%%%%
%%%%%%%%%%%%%%%%%%%%%%%%%
%%%%%%%%%%%%%%%%%%%%%%%%%
\begin{figure*}[!t]
\begin{center}
\includegraphics[scale = 0.925]{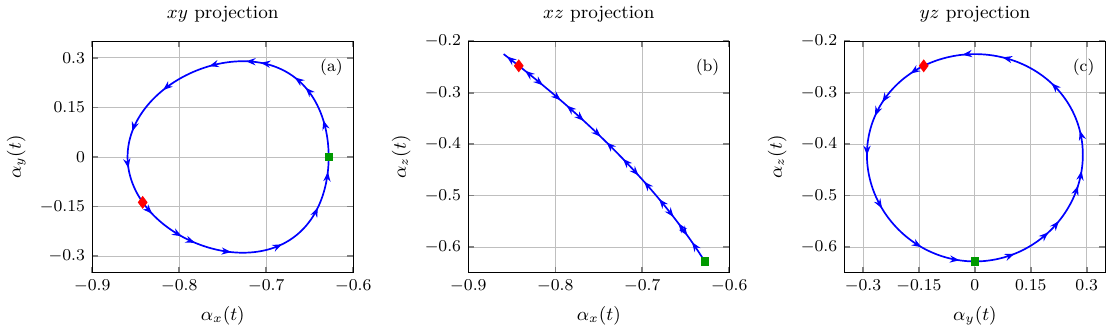}
\caption{(Color online) Parametric plots of the Bloch vector trajectories projected onto the $xy$, $xz$, and $yz$ planes. Each panel shows the time evolution of the corresponding pair of Bloch vector components of the nonlinear single-qubit state: (a) $({\alpha_x}(t),{\alpha_y}(t))$, (b) $({\alpha_x}(t),{\alpha_z}(t))$, and (c) $({\alpha_y}(t),{\alpha_z}(t))$. The arrows indicate the direction of time evolution along the trajectories. The green square and red diamond markers indicate the initial and final points of the dynamics, respectively, over the time interval $Jt \in [0,10]$. The parameters are set to $\Delta = 1$, $J = 1$, $\kappa = 2$, and $\beta = 1$.}
\label{fig:FIG0002}
\end{center}
\end{figure*}
%%%%%%%%%%%%%%%%%%%%%%%%%
%%%%%%%%%%%%%%%%%%%%%%%%%
%%%%%%%%%%%%%%%%%%%%%%%%% 

The aforementioned von Neumann equation implies the set of coupled nonlinear differential equations as
\begin{align}
\label{eq:000000000000017}
{\dot{\alpha}_x}(t) &= - [2\Delta + \kappa{\alpha_z}(t)]{\alpha_y}(t) ~,\\
\label{eq:000000000000018}
{\dot{\alpha}_y}(t) &= [2\Delta + \kappa{\alpha_z}(t)]{\alpha_x}(t) - 2J{\alpha_z}(t) ~,\\
\label{eq:000000000000019}
{\dot{\alpha}_z}(t) &= 2J{\alpha_y}(t) ~,
\end{align}
with ${\dot{\alpha}_l}(t) \equiv d{\alpha_l}(t)/dt$. In what follows, we present analytical solutions to this system of equations for arbitrary values of the nonlinearity strength $\kappa$, provided that $J \neq 0$. We recall that the two-level system is initially prepared in a thermal Gibbs state. Accordingly, the initial conditions at $t = 0$ are given by 
\begin{align}
\label{eq:000000000000020}
{\alpha_x}(0) &= -\frac{J}{\varpi}\tanh(\beta\varpi) ~, \\
\label{eq:000000000000021}
{\alpha_y}(0) &= 0 ~, \\
\label{eq:000000000000022}
{\alpha_z}(0) &= -\frac{\Delta}{\varpi}\tanh(\beta\varpi) ~, 
\end{align}
where $\varpi := \sqrt{{J^2} + {\Delta^2}}$, and which together specify the Bloch vector of the probe state. In Appendix~\ref{sec:0000000000B}, we prove that the system of equations admits the analytical solutions as follows
\begin{align}
\label{eq:000000000000023}
&{\alpha_x}(t) = {C_2} - \frac{\Delta}{J}\left(1 + \frac{3\kappa{q_1}}{4\Delta\left(12\wp(t - {t_*}) - {q_2}\right)} \right.\nonumber\\
&\left. + \frac{\kappa{r}}{4\Delta} \right)\left(r + \frac{3{q_1}}{12\wp(t - {t_*}) - {q_2}} \right) ~,\\
\label{eq:000000000000024}
&{\alpha_y}(t) = - \frac{18 {q_1} \dot{\wp}(t - {t_*})}{J\left(12\wp(t - {t_*}) - {q_2}\right)^2} ~,\\
\label{eq:000000000000025}
&{\alpha_z}(t) = r + \frac{3{q_1}}{12\wp(t - {t_*}) - {q_2}}  ~,
\end{align}
where $\wp(\bullet)$ denotes the Weierstrass elliptical function~\cite{Abramowitz1964,Lawden_D_F,Whittaker_Watson}, and $r\in\mathbb{C}\setminus\{{\alpha_z}(0)\}$ is one of the roots of the fourth-degree polynomial $G(v) = - ({\kappa^2}/{4}){v^4} - 2\kappa\Delta{v^3} + 2({\kappa}{J}{C_2} - 2{\varpi^2}){v^2} + 8\Delta{J}{C_2}v + 4{J^2}({C_1^2} - {C_2^2})$, with
\begin{align}
\label{eq:000000000000026}
{q_1} &= 8\Delta{J}{C_2} + 4({\kappa}J{C_2} - 2{\varpi^2})r - 6\kappa\Delta{r^2} - {\kappa^2}{r^3} ~,\\
\label{eq:000000000000027}
{q_2} &= 2({\kappa}J{C_2} - 2{\varpi^2}) - 6\kappa\Delta{r} - \frac{3}{2}{\kappa^2}{r^2} ~,
\end{align}
and
\begin{align}
\label{eq:000000000000028}
{C_1} &= \tanh(\beta\varpi) ~,\\
\label{eq:000000000000029}
{C_2} &= -\frac{\varpi}{J}\tanh(\beta\varpi) + \frac{\kappa{\Delta^2}}{4J{\varpi^2}}{\tanh^2}(\beta\varpi) ~.
\end{align}
In turn, the parameter $t_*$ corresponds to one of the three nonzero half-periods of the Weierstrass elliptic function that satisfies both of the conditions $\wp(- {t_*}) = ({q_2}/12) + {q_1}/[4({\alpha_z}(0) - r)]$, and $\dot{\wp}(- {t_*}) = 0$, with ${\alpha_z}(0)$ given by Eq.~\eqref{eq:000000000000022}.

In Fig.~\ref{fig:FIG0002}, we present parametric plots of the Bloch vector trajectories in terms of the following pairs of components of the nonlinear single-qubit state: $({\alpha_x}(t),{\alpha_y}(t))$ [Fig.~\ref{fig:FIG0002}(a)], $({\alpha_x}(t),{\alpha_z}(t))$ [Fig.~\ref{fig:FIG0002}(b)], and $({\alpha_y}(t),{\alpha_z}(t))$ [Fig.~\ref{fig:FIG0002}(c)]. The parameters are set to $\Delta = 1$, $J = 1$, $\kappa = 2$, and $\beta = 1$. The arrows indicate the direction of time evolution along the trajectories, while the green square and red diamond markers indicate the initial and final points of the dynamics, respectively, over the time interval $Jt \in [0,10]$. We note that the instantaneous Bloch vector $\vec{\alpha}(t) = ({\alpha_x}(t),{\alpha_y}(t),{\alpha_z}(t))$ traces a closed orbit on the Bloch sphere, thereby exhibiting a characteristic feature of the unitary evolution generated by the nonlinear two-level system.

%%%%%%%%%%%%%%%%%%%%%%%%%%%%%%%%%%%%%%%%%%%%%%%
%%%%%%%%%%%%%%%%%%---SECTION III.A---%%%%%%%%%%%%%%%%%%%
%%%%%%%%%%%%%%%%%%%%%%%%%%%%%%%%%%%%%%%%%%%%%%%

\subsection{QSLs and nonlinear single-qubits}
\label{sec:00000000003A}

%%%%%%%%%%%%%%%%%%%%%%%%%
%%%%%%%%%%%%%%%%%%%%%%%%%
%%%%%%%%%%%%%%%%%%%%%%%%%
\begin{figure}[!t]
\begin{center}
\includegraphics[scale = 1.2]{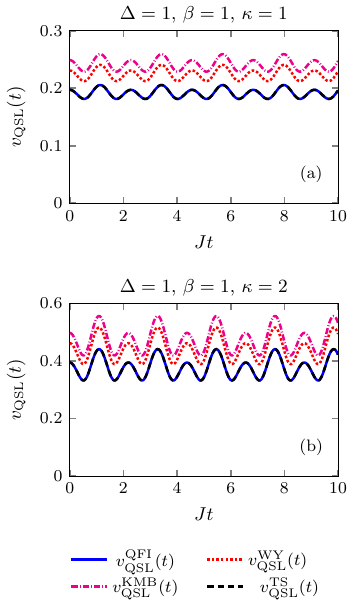}
\caption{(Color online) Quantum speed limit velocities of the single-qubit state subject to a Gross-Pitaevskii nonlinearity $g(x) = \kappa{x^2}$, plotted as functions of the dimensionless parameter $Jt$. The QSL velocities are evaluated using the quantum Fisher information metric, ${v_{\text{QSL}}^{\text{QFI}}}(t)$ (blue solid lines); the Wigner-Yanase skew-information metric, ${v_{\text{QSL}}^{\text{WY}}}(t)$ (red dotted lines); the Kubo-Mori information metric, ${v_{\text{QSL}}^{\text{KM}}}(t)$ (red dotdashed lines); and the trace speed, ${v_{\text{QSL}}^{\text{TS}}}(t)$ (black dashed lines). The nonlinearity strength is (a) $\kappa = 1$, and (b) $\kappa = 2$. In both panels, the probe qubit is initially prepared in a thermal Gibbs state at inverse temperature $\beta = 1$, with $\Delta = 1$ [see Eq.~\eqref{eq:000000000000013}].}
\label{fig:FIG0003}
\end{center}
\end{figure}
%%%%%%%%%%%%%%%%%%%%%%%%%
%%%%%%%%%%%%%%%%%%%%%%%%%
%%%%%%%%%%%%%%%%%%%%%%%%% 
In the following, we investigate the trace speed, and the geometric QSLs go\-ver\-ning the nonlinear dynamics of the driven two-level system. Specifically, for the geometric speeds, we restrict our analysis to the those induced by the QFI, Wigner-Yanase skew information, and Kubo-Mori-Bogoliubov metrics. On the one hand, we have that the trace speed for the single-qubit state is written as [see Eq.~\eqref{eq:000000000000012}]
\begin{align}
\label{eq:000000000000030}
&{v_{\text{QSL}}^{\text{TS}}}(t) = \left\{\left[{J^2} + {\left(\Delta + \frac{\kappa}{2}{\alpha_z}(t)\right)^2}\right]{\alpha^2_y}(t) \right. \nonumber\\ 
&\left. + {\left[J{\alpha_z}(t) - {\alpha_x}(t)\left(\Delta + \frac{\kappa}{2}{\alpha_z}(t)\right)\right]^2} \right\}^{1/2}  ~.
\end{align}
We emphasize that the coefficients ${\alpha_{x,y,z}}(t)$ are given by Eqs.~\eqref{eq:000000000000023},~\eqref{eq:000000000000024}, and~\eqref{eq:000000000000025}. On the other hand, for the geometric speed, we find that the metric-independent contribution vanishes identically, i.e., $\mathcal{C}(t) = 0$ for all $t \geq 0$. This follows from the fact that, under the present unitary dynamics, the vectors $\vec{\alpha}(t)$ and $\dot{\vec{\alpha}}(t)$ remain orthogonal throughout the dynamics. Consequently, the geometric QSL is determined entirely by the metric-dependent contribution ${\mathcal{Q}^{f}}(t)$ as follows [see Eqs.~\eqref{eq:000000000000008},~\eqref{eq:000000000000009} and~\eqref{eq:000000000000010}]
\begin{align}
\label{eq:000000000000031}
{v_{\text{QSL}}^{f}}(t) &= \sqrt{{\mathcal{Q}^{f}}(t)} \nonumber\\
&= \sqrt{\frac{{c_f}({p_+}(t),{p_-}(t))}{2}} \, {v_{\text{QSL}}^{\text{TS}}}(t) ~,
\end{align}
which in turn is related to the trace speed in Eq.~\eqref{eq:000000000000030}. The results in Eqs.~\eqref{eq:000000000000030} and~\eqref{eq:000000000000031} provide useful insights for the nonlinear evolution of nonequilibrium single-qubit state. On the one hand, when considering the QFI metric for which ${c^{\text{QFI}}}({p_+}(t),{p_-}(t)) = 2$ for single-qubit states, we find that the geometric speed is equal to the trace speed, i.e., ${v_{\text{QSL}}^{\text{QFI}}}(t) = {v_{\text{QSL}}^{\text{TS}}}(t)$ for all $t \geq 0$. On the other hand, since we have that ${c^{\text{KMB}}}({p_+}(t),{p_-}(t)) \geq {c^{\text{WY}}}({p_+}(t),{p_-}(t)) \geq 2$ for the Kubo-Mori-Bogoliubov and Wigner-Yanase skew information metrics, we find the hierarchy of speeds 
\begin{equation}
\label{eq:000000000000032}
{v_{\text{QSL}}^{\text{KMB}}}(t) \geq {v_{\text{QSL}}^{\text{WY}}}(t) \geq {v_{\text{QSL}}^{\text{TS}}}(t) ~,
\end{equation}
which is valid for all $t \geq 0$.

In Fig.~\ref{fig:FIG0003} we present the QSL velocities ${v_{\text{QSL}}^{\text{QFI}}}(t)$, ${v_{\text{QSL}}^{\text{WY}}}(t)$, ${v_{\text{QSL}}^{\text{KM}}}(t)$, and ${v_{\text{QSL}}^{\text{TS}}}(t)$ of the single-qubit state subject to a Gross-Pitaevskii nonlinearity $g(u) = \kappa{u^2}$, as functions of the dimensionless parameter $Jt$. We set the initial state initialized in Gibbs state at inverse temperature $\beta = 1$, and $\Delta = 1$. We note that increasing the nonlinearity strength from $\kappa = 1$ [see Fig.~\ref{fig:FIG0003}(a)] to $\kappa = 2$ [see Fig.~\ref{fig:FIG0003}(b)] substantially enhances both the magnitude and temporal modulation of the QSL velocities, indicating that the nonlinear contribution significantly modifies the dynamical evolution and the associated rate of change of the quantum-state distinguishability, as quantified by the respective metrics. The panels further reveal the aforementioned hierarchy of the QSLs, whereas the QFI metric and the trace speed approach coincident values, irrespective of the nonlinearity strength. These results establish a connection between nonlinear quantum dynamics and the metric-dependent geometric characterization of the state distinguishability, with implications for the assessment of QSLs in nonlinear thermometric systems.

%%%%%%%%%%%%%%%%%%%%%%%%%%%%%%%%%%%%%%%%%%%%%%%
%%%%%%%%%%%%%%%%%%---SECTION III.B---%%%%%%%%%%%%%%%%%%%%
%%%%%%%%%%%%%%%%%%%%%%%%%%%%%%%%%%%%%%%%%%%%%%%

\subsection{QFI and stationary equilibrium states}
\label{sec:00000000003B}

Until now, we have focused on the dynamics of nonequilibrium quantum states influenced by the Gross-Pitaevskii nonlinearity. Here, we shift our attention to stationary equilibrium states arising from the nonlinear evolution of the two-level system, which provide a basis for investigating the thermodynamic properties of the corresponding qubits. In the stationary regime of the nonlinear dynamics, we consider the system described by the time-independent state ${\rho_{\text{S}}} = (1/2)(\mathbb{I} + {\vec{\alpha}_{\text{S}}}\cdot\vec{\sigma})$, with ${\vec{\alpha}_{\text{S}}} = ({\alpha_x^{\text{S}}},{\alpha_y^{\text{S}}},{\alpha_z^{\text{S}}})$, and thus Eqs.~\eqref{eq:000000000000017},~\eqref{eq:000000000000018} and~\eqref{eq:000000000000019} reduce to
\begin{align}
\label{eq:000000000000033}
0 &= - (2\Delta + \kappa{\alpha_z^{\text{S}}}){\alpha_y^{\text{S}}} ~,\\
\label{eq:000000000000034}
0 &= (2\Delta + \kappa{\alpha_z^{\text{S}}}){\alpha_x^{\text{S}}} - 2J{\alpha_z^{\text{S}}} ~,\\
\label{eq:000000000000035}
0 &= 2J{\alpha_y^{\text{S}}} ~.
\end{align}
The resulting fixed-point solutions, with $J \neq 0$, can be expressed in terms of the Bloch vector as follows
\begin{equation}
\label{eq:000000000000036}
{\vec{\alpha}_{\text{S}}} = {\alpha_z^{\text{S}}}\left(\frac{2J}{2\Delta + \kappa{\alpha_z^{\text{S}}}}, 0, 1\right) ~,
\end{equation}
which in turn is parameterized by the component ${\alpha_z^{\text{S}}}$. We note that the Euclidean norm of this vector is constrained by $0 \leq \|{\vec{\alpha}_{\text{S}}}\| \leq 1$.
%%%%%%%%%%%%%%%%%%%%%%%%%
%%%%%%%%%%%%%%%%%%%%%%%%%
%%%%%%%%%%%%%%%%%%%%%%%%%
\begin{figure}[!t]
\begin{center}
\includegraphics[scale = 1.2]{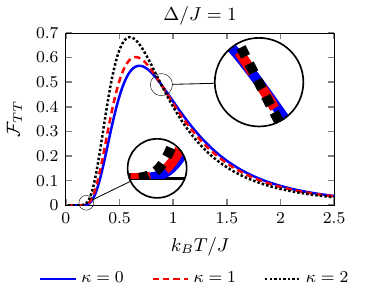}
\caption{(Color online) Quantum Fisher information, ${\mathcal{F}_{TT}}$, as a function of the dimensionless parameter ${k_B}T/J$, for the stationary, equilibrium and nonlinear single-qubit state respective to the dynamics generated by the Landau-Zener Hamiltonian with a Gross-Pitaevskii nonlinearity. The nonlinearity strength is set to $\kappa = 0$ (blue solid line), $\kappa = 1$ (red dashed line), and $\kappa = 2$ (black dotted line). Here we set the parameters $J = 1$, $\Delta = 1$, and ${k_B} = 1$.}
\label{fig:FIG0004}
\end{center}
\end{figure}
%%%%%%%%%%%%%%%%%%%%%%%%%
%%%%%%%%%%%%%%%%%%%%%%%%%
%%%%%%%%%%%%%%%%%%%%%%%%%

The Bloch vector in Eq.~\eqref{eq:000000000000036} characterizes a stationary, but not necessarily equilibrium, quantum state. In what follows, we investigate the possible values of the parameter ${\alpha_z^{\text{S}}}$ for a family of stationary equilibrium states of a nonlinear qubit. Importantly, these states do not coincide with thermal Gibbs states, but instead describe equilibrium configurations at a finite temperature. To do so, we employ Jayne's variational approach within the canonical ensemble, maximizing the entropy functional $S({\rho_{\text{S}}}) - \beta{E}({\rho_{\text{S}}})$, where the von Neumann entropy $S({\rho_{\text{S}}}) = - \text{Tr}({\rho_{\text{S}}}\ln{\rho_{\text{S}}})$ is written as
\begin{equation}
\label{eq:000000000000037}
S({\rho_{\text{S}}}) = -\frac{1}{2}\ln\left(\frac{1 - {\|{\vec{\alpha}_{\text{S}}}\|^2}}{4}\right) + \frac{{\|{\vec{\alpha}_{\text{S}}}\|}}{2}\ln\left(\frac{1 - \|{\vec{\alpha}_{\text{S}}}\|}{1 + \|{\vec{\alpha}_{\text{S}}}\|}\right) ~,
\end{equation} 
with $\|{\vec{\alpha}_{\text{S}}}\| = |{\alpha_z^{\text{S}}}|\sqrt{1 + {4{J^2}}/{(2\Delta + \kappa{\alpha_z^{\text{S}}})^2}}$, while the mean energy $\text{Tr}(({H_{\text{LZ}}} + K){\rho_{\text{S}}})$ yields
\begin{equation}
\label{eq:000000000000038}
E({\rho_{\text{S}}}) = \Delta{\alpha_z^{\text{S}}} + \frac{2{J^2}{\alpha_z^{\text{S}}}}{2\Delta + \kappa{\alpha_z^{\text{S}}}} ~,
\end{equation}
and $\beta = 1/({k_B}T)$ is the Lagrange multiplier associated with the energy constraint. We emphasize that $S({\rho_{\text{S}}})$ characterizes the information-theoretic uncertainty associated with the quantum state and should not, in general, be identified with the thermodynamic entropy. Nevertheless, for stationary states in thermodynamic equilibrium, such an identification is legitimate. 

The variational approach gives $(\partial/\partial{\alpha_{\text{S}}})[S({\rho_{\text{S}}}) - \beta{E}({\rho_{\text{S}}})]\big|_{{\alpha_z^{\text{S}}} = {\alpha_z^{\text{SE}}}} = 0$, which in turn implies the equation
\begin{align}
\label{eq:000000000000039}
&2\beta\Delta{\left(1 + {h^2}({\alpha_z^{\text{SE}}})\right)^{3/2}} = \nonumber\\
& \left(1 + \frac{\Delta}{J}{h^3}({\alpha_z^{\text{SE}}})\right)\ln\left(\frac{1- |{\alpha_z^{\text{SE}}}|\sqrt{1 + {h^2}({\alpha_z^{\text{SE}}})}}{1 + |{\alpha_z^{\text{SE}}}|\sqrt{1 + {h^2}({\alpha_z^{\text{SE}}})}}\right) ~,
\end{align}
where we define the auxiliary function $h({\alpha_z^{\text{SE}}}) := 2J/(2\Delta + \kappa{\alpha_z^{\text{SE}}})$. This equation can be solved nu\-me\-ri\-cally for arbitrary values of the nonlinearity parameter $\kappa \in \mathbb{R}$. In the linear limit, $\kappa = 0$, an analytical solution is obtained as ${\alpha_z^{\text{SE}}} = - (\Delta/\sqrt{{J^2} + {\Delta^2}})\tanh(\beta\sqrt{{J^2} + {\Delta^2}})$, which corresponds to the thermal Gibbs state related to the Landau-Zener Hamiltonian.

Next, we investigate the quantum Fisher information [see Eq.~\eqref{eq:000000000000006}] with respect to temperature for the stationary equilibrium states characterized by the Bloch vector ${\vec{\alpha}_{\text{SE}}} = {\alpha_z^{\text{SE}}}\left({2J}/{(2\Delta + \kappa{\alpha_z^{\text{SE}}})}, 0, 1\right)$, where ${\alpha_z^{\text{SE}}} = {\alpha_z^{\text{SE}}}(T)$ is determined solving Eq.~\eqref{eq:000000000000039}, subject to the constraint $0 \leq \|{\vec{\alpha}_{\text{SE}}}\| \leq 1$. In Fig.~\ref{fig:FIG0004}, we plot the QFI ${\mathcal{F}_{TT}}$, as a function of the temperature $T$, for the nonlinear stationary equilibrium state of a single-qubit governed by the Landau-Zener Hamiltonian with a Gross-Pitaevskii nonlinearity. We observe the nonlinearity can enhance the thermometric precision, as evidenced by the increase in ${\mathcal{F}_{TT}}$ with growing nonlinearity strength. This enhancement becomes more pronounced for larger values of $\kappa$, although it is restricted to temperatures below a characteristic crossover temperature. In the low temperature regime, the QFI is zero for both the linear ($\kappa = 0$) and nonlinear ($\kappa \neq 0$) cases. As the temperature increases, ${\mathcal{F}_{TT}}$ initially increases, reaches a maximum, and subsequently decreases monotonically. At sufficiently high temperatures, the curves corresponding to different values of $\kappa$ converge toward the same asymptotic value, indicating that the influence of the nonlinearity becomes negligible in this regime. 

The insets in Fig.~\ref{fig:FIG0004} further highlight two relevant features. First, the onset of nonzero QFI occurs at lower temperatures for $\kappa = 2$ than $\kappa = 0$ and $\kappa = 1$, thus demonstrating that the nonlinear signature constitutes a useful resource for metrological tasks in this regime, compared to the linear counterpart. Second, the curves exhibit a crossover at a characteristic temperature, beyond which the nonlinearity no longer provides a metrological advantage. In particular, above this temperature, the linear regime ($\kappa = 0$) yields a larger QFI than the strongly nonlinear regime ($\kappa = 2$). These results indicate that, for stationary equilibrium nonlinear qubits, the metrological usefulness of the nonlinearity is temperature dependent. Furthermore, we note that stronger nonlinear strength do not necessarily lead to enhance thermometric precision.

%%%%%%%%%%%%%%%%%%%%%%%%%%%%%%%%%%%%%%%%%%%%%%%
%%%%%%%%%%%%%%%%%%---SECTION IV---%%%%%%%%%%%%%%%%%%%%%
%%%%%%%%%%%%%%%%%%%%%%%%%%%%%%%%%%%%%%%%%%%%%%%

\section{Nonlinear two-qubit dynamics}
\label{sec:00000000004}

Let ${\mathcal{H}^{\mathcal{T}}}\otimes{\mathcal{H}^{\mathcal{P}}}$ denote the Hilbert space of a composite system consisting of a thermometer qubit and a probe qubit, associated with the subspaces ${\mathcal{H}^{\mathcal{T}}}$ and ${\mathcal{H}^{\mathcal{P}}}$, respectively. The quantum dynamics of the composite system is governed by the nonlinear von Neumann equation
\begin{equation}
\label{eq:000000000000040}
i\frac{\partial}{\partial{t}}{\rho_{\mathcal{TP}}}(t) = [{H_{\mathcal{TP}}}(t), {\rho_{\mathcal{TP}}}(t)] ~,
\end{equation}
with the global Hamiltonian
\begin{equation}
\label{eq:000000000000041}
{H_{\mathcal{TP}}}(t) = ({H_{\mathcal{T}}} + {K_{\mathcal{T}}}(t))\otimes{\sigma_0^{\mathcal{P}}} + {\sigma_0^{\mathcal{T}}}\otimes{H_{\mathcal{P}}} + {H^{\mathcal{T}\mathcal{P}}_{int}} ~,
\end{equation}
where ${\sigma_0^{\mathcal{T},\mathcal{P}}}$ defines the identity operators acting on the respective subsystem Hilbert spaces. The density ope\-ra\-tor ${\rho_{\mathcal{TP}}}(t)$ denotes the instantaneous state of the composite system at time $t \geq 0$, and its Fano's representation in the two-qubit Pauli basis is given by~\cite{GeometryofQuantumStates}
\begin{equation}
\label{eq:000000000000042}
{\rho_{\mathcal{TP}}}(t) = \frac{1}{4}\, {\sum_{j,l \in \{0,x,y,z\}}} {\alpha_{j,l}}(t)\, {\sigma_j^{\mathcal{T}}}\otimes{\sigma_l^{\mathcal{P}}} ~,
\end{equation}
where the expansion coefficients reads
\begin{equation}
\label{eq:000000000000043}
{\alpha_{j,l}}(t) = {\text{Tr}_{\mathcal{TP}}}[({\sigma_j^{\mathcal{T}}}\otimes{\sigma_l^{\mathcal{P}}}){\rho_{\mathcal{TP}}}(t)] ~, 
\end{equation}
with ${\alpha_{0,0}}(t) = 1$ for all $t \geq 0$, as required by the nor\-ma\-li\-za\-tion constraint ${\text{Tr}_{\mathcal{TP}}}[{\rho_{\mathcal{TP}}}(t)] = 1$. The corresponding reduced states of the thermometer and the probe qubit are obtained by tracing out the complementary subsystem and can be expressed as
\begin{align}
\label{eq:000000000000044}
{\rho_{\mathcal{T},\mathcal{P}}}(t) &= {\text{Tr}_{\mathcal{P},\mathcal{T}}}[{\rho_{\mathcal{TP}}}(t)] \nonumber\\
&= \frac{1}{2}({\sigma_0^{\mathcal{T},\mathcal{P}}} + {\vec{\alpha}_{\mathcal{T},\mathcal{P}}}(t)\cdot\vec{\sigma}_{\mathcal{T},\mathcal{P}}) ~,
\end{align}
where ${\vec{\sigma}_{\mathcal{T},\mathcal{P}}} = ({\sigma_x^{\mathcal{T},\mathcal{P}}},{\sigma_y^{\mathcal{T},\mathcal{P}}},{\sigma_z^{\mathcal{T},\mathcal{P}}})$ denotes the vector of Pauli matrices for each subsystem, while ${\vec{\alpha}_{\mathcal{T}}}(t) = ({\alpha_{x,0}}(t),{\alpha_{y,0}}(t),{\alpha_{z,0}}(t))$ and ${\vec{\alpha}_{\mathcal{P}}}(t) = ({\alpha_{0,x}}(t),{\alpha_{0,y}}(t),{\alpha_{0,z}}(t))$ characterize the Bloch vectors of the single-qubit states of the thermometer and the probe qubit, respectively.
%%%%%%%%%%%%%%%%%%%%%%%%%
%%%%%%%%%%%%%%%%%%%%%%%%%
%%%%%%%%%%%%%%%%%%%%%%%%%
\begin{figure*}[!t]
\begin{center}
\includegraphics[scale = 0.9]{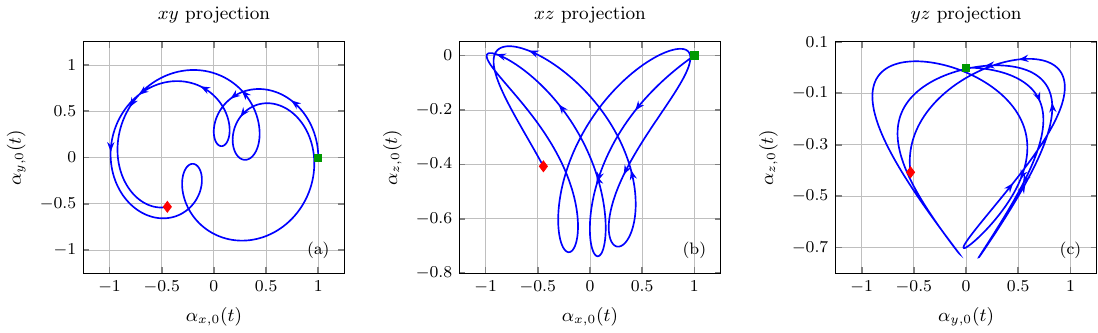}
\caption{(Color online) Parametric plots of the Bloch vector trajectories of the instantaneous, nonlinear, reduced single-qubit state of the thermometer, projected onto the $xy$, $xz$, and $yz$ planes. Each panel shows the time evolution of the corresponding pair of Bloch vector components: (a) $({\alpha_{x,0}}(t),{\alpha_{y,0}}(t))$, (b) $({\alpha_{x,0}}(t),{\alpha_{z,0}}(t))$, and (c) $({\alpha_{y,0}}(t),{\alpha_{z,0}}(t))$. The arrows indicate the direction of time evolution along the trajectories. The green square and red diamond markers indicate the initial and final points of the dynamics, respectively, over the time interval $Jt \in [0,10]$. The parameters are set to ${\Delta_{\mathcal{T}}} = {\Delta_{\mathcal{P}}} = 1$, $\gamma = 0.5$, $J = 1$, $\kappa = 1$, $a = 0.5$, and $\beta = 1$.}
\label{fig:FIG0005}
\end{center}
\end{figure*}
%%%%%%%%%%%%%%%%%%%%%%%%%
%%%%%%%%%%%%%%%%%%%%%%%%%
%%%%%%%%%%%%%%%%%%%%%%%%% 

The local Hamiltonians entering Eq.~\eqref{eq:000000000000041} are given by
\begin{equation}
\label{eq:000000000000045}
{H_{\mathcal{T}}} = {\Delta_{\mathcal{T}}}{\sigma_z^{\mathcal{T}}}
\end{equation}
for the thermometer qubit, and
\begin{equation}
\label{eq:000000000000046}
{H_{\mathcal{P}}} = {\Delta_{\mathcal{P}}}{\sigma_z^{\mathcal{P}}}
\end{equation}
for the probe qubit, where ${\Delta_{\mathcal{T}}}$ and ${\Delta_{\mathcal{P}}}$ are the energy-gap parameters, which are assumed to be distinct, ${\Delta_{\mathcal{T}}} \neq {\Delta_{\mathcal{P}}}$. The interaction between the thermometer and the probe qubit is described by the time-independent Hamiltonian ${H^{\mathcal{T}\mathcal{P}}_{int}}$, which we take to be the anisotropic $XY$ spin-half interaction~\cite{Kamta2002}
\begin{equation}
\label{eq:000000000000047}
{H^{\mathcal{T}\mathcal{P}}_{int}} = \frac{J}{2}\left((1 + \gamma){\sigma_x^{\mathcal{T}}}\otimes{\sigma_x^{\mathcal{P}}} + (1 - \gamma){\sigma_y^{\mathcal{T}}}\otimes{\sigma_y^{\mathcal{P}}}\right) ~,
\end{equation}
where $J$ denotes the exchange coupling strength, and $\gamma \in [0,1]$ is the anisotropy parameter. The interaction is ferromagnetic for $J < 0$ and antiferromagnetic for $J > 0$. The model encompasses the isotropic $XX$ interaction in the limit $\gamma = 0$, and reduces to an Ising-type coupling along the $x$ direction for $\gamma = 1$. Finally, ${K_{\mathcal{T}}}(t)$ accounts for a time-dependent non\-li\-near contribution acting exclusively on the thermometer subspace. Its matrix ele\-ments are specified by $\langle{x_{\mathcal{T}}}|({K_{\mathcal{T}}}|{y_{\mathcal{T}}}\rangle) = g(|\langle{x_{\mathcal{T}}}|{y_{\mathcal{T}}}\rangle|)\langle{x_{\mathcal{T}}}|{y_{\mathcal{T}}}\rangle$, with $|{x_{\mathcal{T}}}\rangle,|{y_{\mathcal{T}}}\rangle \in {\mathcal{H}_{\mathcal{T}}}$, where $g(u) = \kappa{u^2}$ is a Gross-Pitaevskii nonlinearity~\cite{PhysRevA.93.022314,Gross_1961,Pitaevskii_1961}. Accordingly, ${K_{\mathcal{T}}}(t)$ can be expressed in diagonal form in the computational basis as 
\begin{equation}
\label{eq:000000000000048}
{K_{\mathcal{T}}}(t) = \frac{\kappa}{2}{\sum_{\ell = 0,1}} \, \left(1 + {(-1)^{\ell}}{\alpha_{z,0}}(t)\right)|{\ell_{\mathcal{T}}}\rangle\langle{\ell_{\mathcal{T}}}| ~,
\end{equation}
where ${\sigma_z^{\mathcal{T}}}|{\ell_{\mathcal{T}}}\rangle = {(-1)^{\ell}}|{\ell_{\mathcal{T}}}\rangle$, with $\ell \in \{0,1\}$, and ${\alpha_{z,0}}(t)$ is the $z$-component of the thermometer's reduced Bloch vector.

In what follows, we consider the composite system to be initialized in an uncorrelated state of the form
\begin{equation}
\label{eq:000000000000049}
{\rho_{\mathcal{TP}}}(0) = |{\psi_{\mathcal{T}}}(a)\rangle\langle{\psi_{\mathcal{T}}}(a)| \otimes {\rho_{\mathcal{P}}}(0) ~,
\end{equation}
where the probe qubit is initially in thermal equilibrium at a finite temperature $T$, with density operator 
\begin{equation}
\label{eq:000000000000050}
{\rho_{\mathcal{P}}}(0) = {Z^{-1}_{\mathcal{P}}}{e^{-\beta{H_{\mathcal{P}}}}} ~, 
\end{equation}
where ${Z_{\mathcal{P}}} = {\text{Tr}_{\mathcal{P}}}({e^{-\beta{H_{\mathcal{P}}}}})$ is the corresponding partition function, ${H_{\mathcal{P}}} = {\Delta_{\mathcal{P}}}{\sigma_z^{\mathcal{P}}}$ is the bare Hamiltonian of the probe qubit, and $\beta = 1/({k_B}T)$, with $k_B$ denoting the Boltzmann constant. In contrast, the thermometer qubit is initially prepared in the pure state 
\begin{equation}
\label{eq:000000000000051}
|{\psi_{\mathcal{T}}}(a)\rangle = \sqrt{a}|{0_{\mathcal{T}}}\rangle + \sqrt{1 - a}|{1_{\mathcal{T}}}\rangle ~, 
\end{equation}
where $a \in [0,1]$ is a parameter the continuously interpolates between the excited state, $|{\psi_{\mathcal{T}}}(0)\rangle = |{1_{\mathcal{T}}}\rangle$, and the ground state, $|{\psi_{\mathcal{T}}}(1)\rangle = |{0_{\mathcal{T}}}\rangle$. For intermediate values $0 < a < 1$, the thermometer is prepared in a coherent superposition of the computational basis states $\{|{0_{\mathcal{T}}}\rangle,|{1_{\mathcal{T}}}\rangle\}$. The initial preparation of the composite system determines the following set of boundary conditions for the expansion coefficients [see Eq.~\eqref{eq:000000000000043}]: ${\alpha_{0,0}}(0) = 1$, ${\alpha_{0,z}}(0) = - \text{tanh}(\beta{\Delta_{\mathcal{P}}})$, ${\alpha_{x,0}}(0) = 2\sqrt{a(1 - a)}$, ${\alpha_{z,0}}(0) = 2a - 1$, ${\alpha_{x,z}}(0) = - 2\sqrt{a(1 - a)}\text{tanh}(\beta{\Delta_{\mathcal{P}}})$, and ${\alpha_{z,z}}(0) = (1 - 2a)\text{tanh}(\beta{\Delta_{\mathcal{P}}})$, whereas all remaining coefficients ${\alpha_{j,l}}(0)$ vanish.

The subsequent evolution of the composite system is governed by Eqs.~\eqref{eq:000000000000040},~\eqref{eq:000000000000041},~\eqref{eq:000000000000042}, which constitute a set of sixteen coupled differential equations for the coefficients ${\alpha_{j,l}}(t)$, which we present in Appendix~\ref{sec:0000000000C}. We solve this system imposing the initial conditions specified above. While the resulting equations can be solved analytically in the linear regime, the nonlinear dynamics generally requires a numerical approach. Once these coefficients have been determined, the reduced state of the thermometer is fully characterized by the Bloch vector ${\vec{\alpha}_{\mathcal{T}}}(t) = ({\alpha_{x,0}}(t),{\alpha_{y,0}}(t),{\alpha_{z,0}}(t))$ [see Eq.~\eqref{eq:000000000000044}]. This provides the key ingredients for our subsequent analysis of the geometric QSLs, QFI, and trace speed. 

In Fig.~\ref{fig:FIG0005}, we present parametric plots of the Bloch vector trajectories associated with the nonlinear single-qubit state of the thermometer, considering the following pairs of Bloch vector components: $({\alpha_{x,0}}(t),{\alpha_{y,0}}(t))$ [Fig.~\ref{fig:FIG0005}(a)], $({\alpha_{x,0}}(t),{\alpha_{z,0}}(t))$ [Fig.~\ref{fig:FIG0005}(b)], and  $({\alpha_{y,0}}(t),{\alpha_{z,0}}(t))$ [Fig.~\ref{fig:FIG0005}(c)]. The parameters are set to ${\Delta_{\mathcal{T}}} = {\Delta_{\mathcal{P}}} = 1$, $\gamma = 0.5$, $J = 1$, $\kappa = 1$, $a = 0.5$, and $\beta = 1$. We observe that, when the thermometer is initialized in a coherent superposition state with $0 < a < 1$, the trajectory traced by its instantaneous Bloch vector is no longer closed, reflecting the nonunitary character of its reduced dynamics. In particular, when the thermometer is initialized in its ground state ($a = 1$), its instantaneous reduced state remains incoherent in the computational basis, and the corresponding Bloch vector trajectory is a straight line along the $z$ axis. We note that varying the nonlinearity strength $\kappa$ and anisotropy parameter $\gamma$, introducing an imbalance between the energy gap-parameters ${\Delta_{\mathcal{T}}}$ and ${\Delta_{\mathcal{P}}}$, or choosing different values of the inverse temperature parameter $\beta$ affects only the complexity of the Bloch vector trajectories.

%%%%%%%%%%%%%%%%%%%%%%%%%
%%%%%%%%%%%%%%%%%%%%%%%%%
%%%%%%%%%%%%%%%%%%%%%%%%%
\begin{figure*}[!t]
\begin{center}
\includegraphics[scale=0.95]{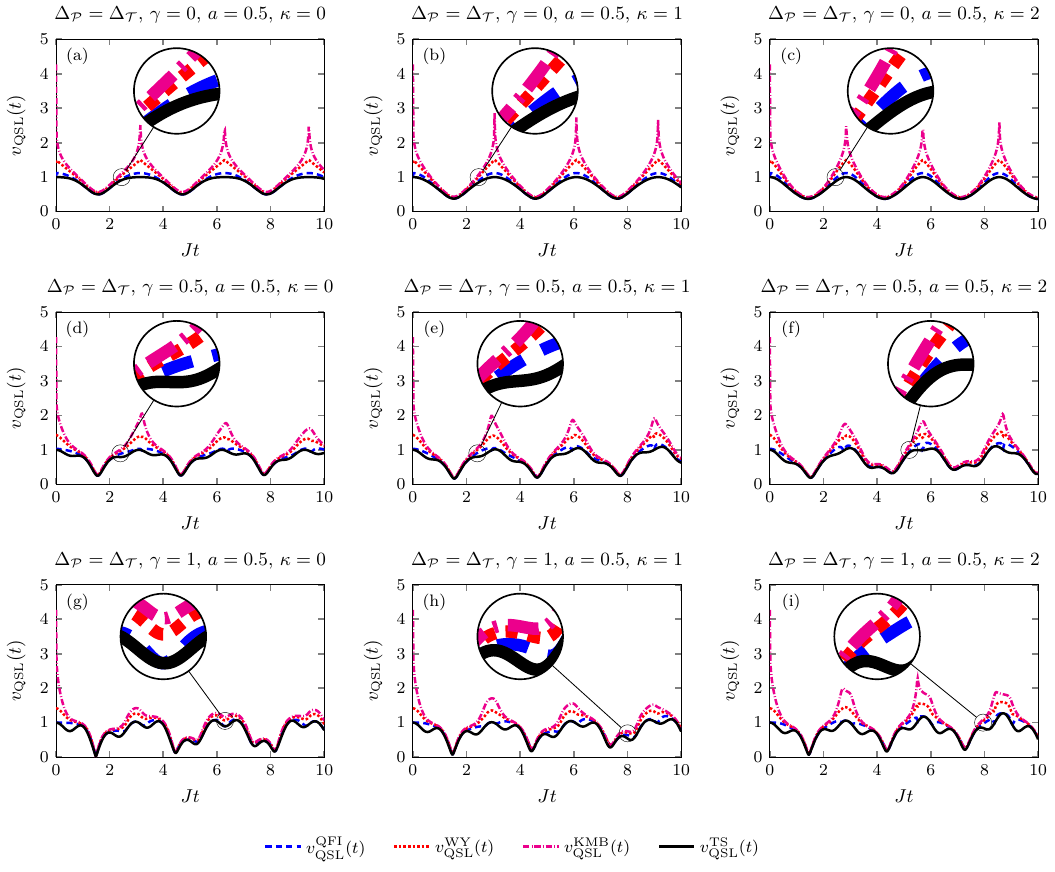}
\caption{(Color online) Quantum speed limits for the nonlinear thermometer subject to a Gross-Pitaevskii nonlinearity $g(u) = \kappa{u^2}$, plotted as functions of the dimensionless parameter $Jt$. The QSL velocities are evaluated using the quantum Fisher information metric, ${v_{\text{QSL}}^{\text{QFI}}}$ (blue dashed lines); the Wigner-Yanase skew-information metric, ${v_{\text{QSL}}^{\text{WY}}}$ (red dotted lines); the Kubo-Mori information metric, ${v_{\text{QSL}}^{\text{KM}}}$ (red dotdashed lines); and the trace speed, ${v_{\text{QSL}}^{\text{TS}}}$ (black solid lines). The nonlinearity strength is set to $\kappa = 0$ [(a), (d), and (g)], $\kappa = 1$ [(b), (e), and (h)], and $\kappa = 2$ [(c), (f), and (i)]. The interaction between the thermometer and the probe qubit described by the $XY$ coupling, with anisotropy parameters $\gamma = 0$ [(a), (b), and (c)], $\gamma = 0.5$ [(d), (e), and (f)], and $\gamma = 1$ [(g), (h), (i)]. The energy-gap parameters are fixed at ${\Delta_{\mathcal{P}}} = {\Delta_{\mathcal{T}}} = 1$. The probe qubit is initially prepared in a thermal Gibbs state at inverse temperature $\beta = 1$ [see Eq.~\eqref{eq:000000000000048}], while the thermometer is initialized in a coherent superposition state with $a = 0.5$ [see Eq.~\eqref{eq:000000000000049}].}
\label{fig:FIG0006}
\end{center}
\end{figure*}
%%%%%%%%%%%%%%%%%%%%%%%%%
%%%%%%%%%%%%%%%%%%%%%%%%%
%%%%%%%%%%%%%%%%%%%%%%%%%

%%%%%%%%%%%%%%%%%%%%%%%%%%%%%%%%%%%%%%%%%%%%%%%
%%%%%%%%%%%%%%%%%%---SECTION V.A---%%%%%%%%%%%%%%%%%%%%
%%%%%%%%%%%%%%%%%%%%%%%%%%%%%%%%%%%%%%%%%%%%%%%

\subsection{Geometric speed limits, QFI, and nonlinear qubits}
\label{sec:00000000004A}

In what follows, we investigate the QFI associated with the inverse temperature, ${\mathcal{F}_{\beta\beta}}(t)$, as well as the family of geometric QSLs for the instantaneous reduced density matrix of the thermometer. Specifically, we consider QSL velocities associated with three information metrics: (i) the quantum Fisher information metric, ${v_{\text{QSL}}^{\text{QFI}}}(t)$, (ii) the Wigner-Yanase skew information metric, ${v_{\text{QSL}}^{\text{WY}}}(t)$, (iii) the Kubo-Mori-Bogoliubov metric, ${v_{\text{QSL}}^{\text{KM}}}(t)$. These QSLs are evaluated using Eq.~\eqref{eq:000000000000006},~\eqref{eq:000000000000008},~\eqref{eq:000000000000009} and~\eqref{eq:000000000000010}. We point out that these quantities are evaluated using Eq.~\eqref{eq:000000000000006},~\eqref{eq:000000000000008},~\eqref{eq:000000000000009} and~\eqref{eq:000000000000010}, in terms of the Bloch vector ${\vec{\alpha}_{\mathcal{T}}}(t) = ({\alpha_{x,0}}(t),{\alpha_{y,0}}(t),{\alpha_{z,0}}(t))$.

In Fig.~\ref{fig:FIG0006}, we plot the family of geometric QSLs as functions of the dimensionless parameter $Jt$, for fixed energy-gap parameters ${\Delta_{\mathcal{P}}} = {\Delta_{\mathcal{T}}}$, with the probe qubit initially prepared in a thermal Gibbs state at inverse temperature, and the thermometer initialized in a coherent superposition state with $a = 0.5$. We set the nonlinearity strengths $\kappa = 0,1,2$. The interaction between the thermometer and the probe qubit described by the $XY$ coupling, with anisotropy parameters $\gamma = 0, 0.5, 1$. The panels reveal that the QSL velocities exhibit a rich oscillatory structure whose characteristics depend on both the nonlinearity strength $\kappa$ and the anisotropy parameter $\gamma$. We observe that the QSLs based on QFI, WY and KMB metrics, and also the trace speed, display correlated oscillations, with maxima and minima occurring at approximately the same evolution times. Nevertheless, their quantitative predictions differ systematically, particularly around the local maxima, where the separation of the curves becomes more pronounced. The KMB velocity exhibits the largest values, followed by the WY and QFI velocities, whereas the trace speed velocity provides the lowest values, thus satisfying the hierarchy of speeds 
\begin{equation}
\label{eq:000000000000052}
{v_{\text{QSL}}^{\text{KMB}}}(t) \geq {v_{\text{QSL}}^{\text{WY}}}(t) \geq {v_{\text{QSL}}^{\text{QFI}}}(t) \geq {v_{\text{QSL}}^{\text{TS}}}(t)
\end{equation}
which remains valid for all $t \geq 0$. This is illustrated in Figs.~\ref{fig:FIG0006}(a),~\ref{fig:FIG0006}(b) and~\ref{fig:FIG0006}(c), where the four QSLs display a clear separation near the maxima of the curves. The same ordering is observed in Figs.~\ref{fig:FIG0006}(d),~\ref{fig:FIG0006}(e) and~\ref{fig:FIG0006}(f), although the oscillatory profiles become more structured, with deeper minima and additional modulations. In Figs.~\ref{fig:FIG0006}(g),~\ref{fig:FIG0006}(h) and~\ref{fig:FIG0006}(i), the differences between the geometric approaches remain visible, but their relative separation and temporal profiles are modified by the stronger anisotropy. The magnified regions show that there is no crossover between the curves. We note that the geome\-tric speeds coincide with the trace speed at certain critical times corresponding to local minima. These observations indicate that, although the different geometric constructions capture the same underlying dynamical features, they assign distinct quantitative values to the instantaneous speed-limit characterization.
%%%%%%%%%%%%%%%%%%%%%%%%%
%%%%%%%%%%%%%%%%%%%%%%%%%
%%%%%%%%%%%%%%%%%%%%%%%%%
\begin{figure*}[!t]
\begin{center}
\includegraphics[scale=0.95]{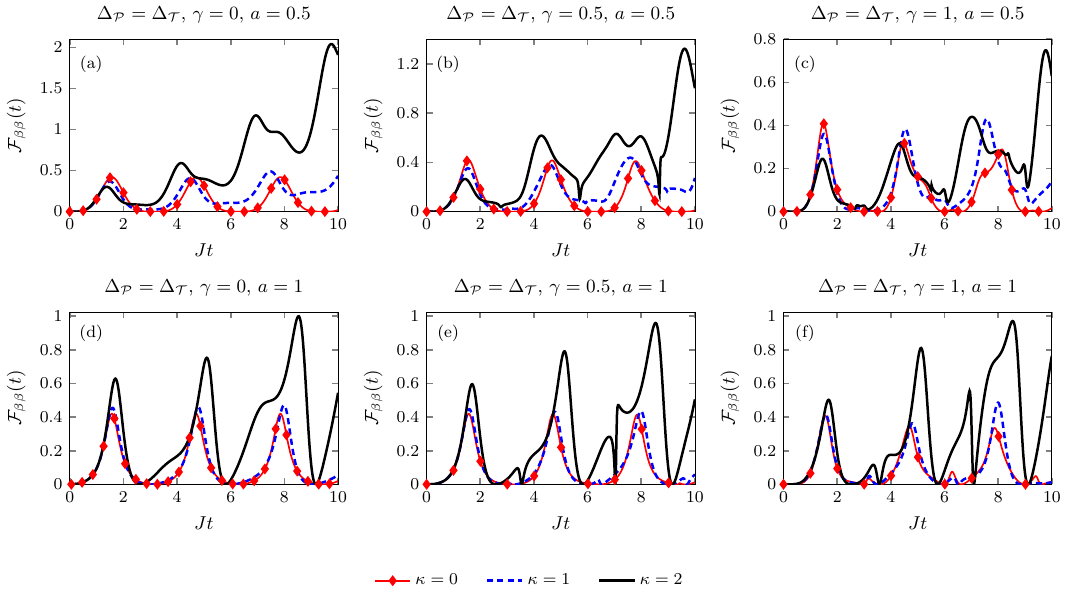}
\caption{(Color online) Quantum Fisher information for temperature as a function of the dimensionless parameter $Jt$, for the nonlinear thermometer subject to a Gross-Pitaevskii nonlinearity $g(u) = \kappa{u^2}$. The nonlinearity strength is set to $\kappa = 0$ (red solid lines with diamond markers), $\kappa = 1$ (blue dashed lines), and $\kappa = 2$ (black solid lines). The interaction between the thermometer and the probe qubit is described by the $XX$ coupling with $\gamma = 0$ [(a) and (d)], the $XY$ coupling with anisotropy parameter $\gamma = 0.5$ [(b) and (e)], and the Ising-type coupling along the $x$ direction with $\gamma = 1$ [(c) and (f)]. The energy-gap parameters are fixed at ${\Delta_{\mathcal{P}}} = {\Delta_{\mathcal{T}}} = 1$. The probe qubit is initially prepared in the thermal Gibbs state at inverse temperature $\beta = 1$ [see Eq.~\eqref{eq:000000000000048}]. We set the initial state of the thermometer to a coherent superposition state with $a = 0.5$ [(a), (b), and (c)], and to its ground state with $a = 1$ [(d), (e), and (f)] [see Eq.~\eqref{eq:000000000000049}].}
\label{fig:FIG0007}
\end{center}
\end{figure*}
%%%%%%%%%%%%%%%%%%%%%%%%%
%%%%%%%%%%%%%%%%%%%%%%%%%
%%%%%%%%%%%%%%%%%%%%%%%%%

Overall, the influence of the Gross-Pitaevskii term is strongly dependent on the anisotropy, and its effects cannot be characterized by a simple monotonic enhancement or suppression of the QSL velocities. In fact, for $\gamma = 0$, Figs.~\ref{fig:FIG0006}(a),~\ref{fig:FIG0006}(b) and~\ref{fig:FIG0006}(c), the QSL velocities exhibit relatively regular oscillations. We observe that increasing $\kappa$ modifies the amplitudes of the recurrent maxima and the detailed separation among the geometric velocities, while the principal oscillatory pattern remains approximately preserved. Increasing the anisotropy to $\gamma = 0.5$, Figs.~\ref{fig:FIG0006}(d),~\ref{fig:FIG0006}(e) and~\ref{fig:FIG0006}(f), changes the oscillation amplitudes and produces more pronounced modulations between successive extrema, particularly in the trace-speed profile. For $\gamma = 1$, Figs.~\ref{fig:FIG0006}(g),~\ref{fig:FIG0006}(h) and~\ref{fig:FIG0006}(i) exhibit an even more structured modulation, with the nonlinear strength influencing both the relative amplitudes and the temporal distribution of the peaks. Furthermore, the magnified regions show that the quantitative differences among the geometric approaches persist throughout the explored parameter regimes, although their relative separation depends on both $\gamma$ and $\kappa$. These results demonstrates that the nonlinear interaction and the anisotropy of the thermometer-probe coupling provide complementary control parameters for shaping the geometric QSL characterization. It also highlights the importance of considering different information-geometric metrics, since the resulting QSL velocities, despite capturing common dynamical features, are quantitatively inequivalent.

%%%%%%%%%%%%%%%%%%%%%%%%%
%%%%%%%%%%%%%%%%%%%%%%%%%
%%%%%%%%%%%%%%%%%%%%%%%%%
\begin{figure*}[!t]
\begin{center}
\includegraphics[scale=0.95]{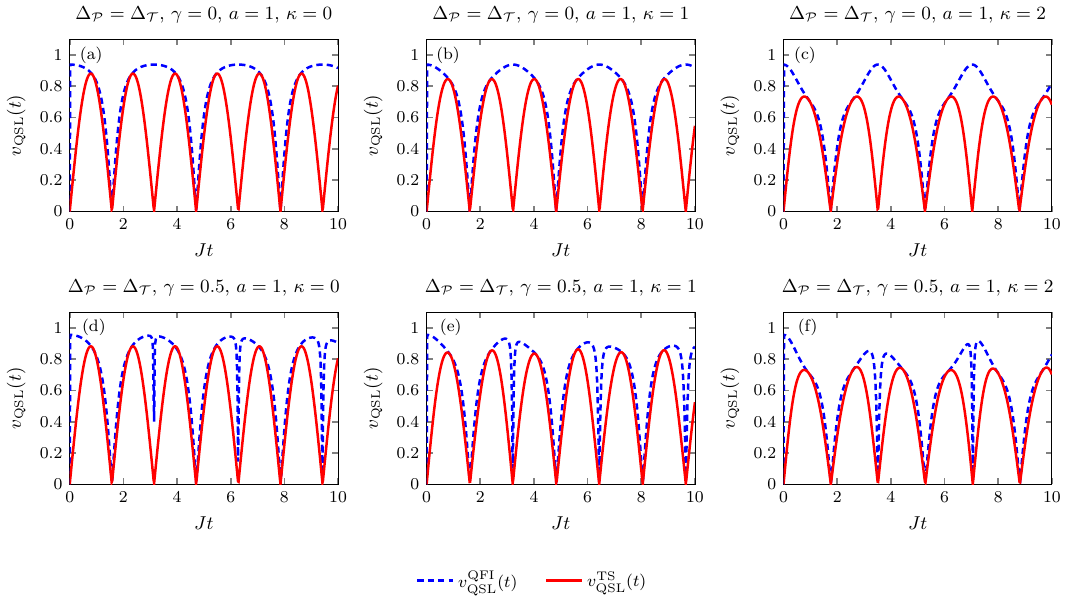}
\caption{(Color online) Quantum speed limits for the nonlinear thermometer subject to a Gross-Pitaevskii nonlinearity of the form $g(u) = \kappa{u^2}$, as functions of the dimensionless parameter $Jt$. The QSLs are evaluated using the quantum Fisher information metric, ${v_{\text{QSL}}^{\text{QFI}}}$ (blue dashed lines), and the trace speed, ${v_{\text{QSL}}^{\text{TS}}}$ (red solid lines). The nonlinearity strength is set to $\kappa = 0$ [(a) and (d)], $\kappa = 1$ [(b) and (e)], and $\kappa = 2$ [(c) and (f)]. The interaction between the thermometer and the probe qubit is described by the $XX$ coupling with $\gamma = 0$ [(a), (b), and (c)], and by the $XY$ coupling with anisotropy parameter $\gamma = 0.5$ [(d), (e), and (f)]. The energy-gap parameters are fixed at ${\Delta_{\mathcal{P}}} = {\Delta_{\mathcal{T}}} = 1$. Initially, the probe qubit is prepared in a thermal Gibbs state at inverse temperature $\beta = 1$ [see Eq.~\eqref{eq:000000000000048}], while the thermometer is initialized in its ground state ($a = 1$) [see Eq.~\eqref{eq:000000000000049}].}
\label{fig:FIG0008}
\end{center}
\end{figure*}
%%%%%%%%%%%%%%%%%%%%%%%%%
%%%%%%%%%%%%%%%%%%%%%%%%%
%%%%%%%%%%%%%%%%%%%%%%%%%

Next, Fig.~\ref{fig:FIG0007} displays the quantum Fisher information for the inverse of temperature, ${\mathcal{F}_{\beta\beta}}$, as a function of the dimensionless interaction time $Jt$, for different Gross-Pitaevskii nonlinearity strengths, coupling anisotropies, and initial states of the thermometer. For the coherent superposition initial state ($a = 0.5$), shown in Figs.~\ref{fig:FIG0007}(a),~\ref{fig:FIG0007}(b), and~\ref{fig:FIG0007}(c), the QFI exhibits pronounced oscillations whose profiles depend strongly on both $\kappa$ and $\gamma$. In particular, increasing the nonlinearity strength to $\kappa = 2$ leads to a substantial enhancement of the QFI at longer interaction times, compared to those obtained for $\kappa = 0$ and $\kappa = 1$. The dependence on the coupling anisotropy is clarified since changing $\gamma$ modifies the peak amplitudes and the temporal modulation of the QFI, with the Ising-type interaction ($\gamma = 1$) displaying a distinct oscillatory profile. For the ground-state initial condition ($a = 1$), shown in Figs.~\ref{fig:FIG0007}(d),~\ref{fig:FIG0007}(e), and~\ref{fig:FIG0007}(f), the QFI exhibits a more regular sequence of pronounced peaks, with their positions remaining approximately unchanged as $\kappa$ and $\gamma$ vary. Nevertheless, the peak amplitudes increase markedly with the nonlinearity strength, particularly for $\kappa = 2$, indicating an enhanced sensitivity of the thermometer's state to changes in the inverse temperature. By comparison, the curves for $\kappa = 0$ and $\kappa = 1$ remain relatively close. Taken together, these results show that the enhancement of temperature-estimation precision induced by the Gross-Pitaevskii nonlinearity depends on the initial preparation of the thermometer and on the anisotropy parameter. In particular, the nonlinearity produces a pronounced enhancement of the QFI in both initial-state configurations, while its influence on the temporal structure is more marked for the coherent-superposition state.

%%%%%%%%%%%%%%%%%%%%%%%%%
%%%%%%%%%%%%%%%%%%%%%%%%%
%%%%%%%%%%%%%%%%%%%%%%%%%
\begin{figure*}[!t]
\begin{center}
\includegraphics[scale=0.95]{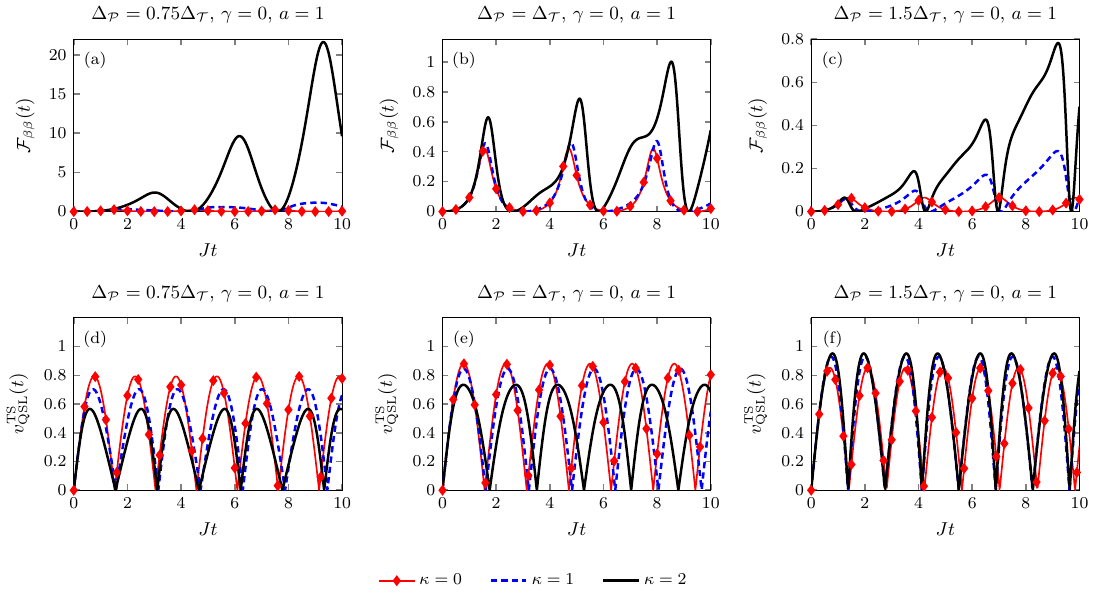}
\caption{(Color online) Quantum Fisher information for temperature, ${\mathcal{F}_{\beta\beta}}$ [(a), (b), (c)], and quantum speed limit based on the trace speed, $v_{\text{QSL}}^{\text{TS}}$ [(d), (e), (f)], as a function of the dimensionless parameter $Jt$, for the nonlinear thermometer subject to a Gross-Pitaevskii nonlinearity $g(u) = \kappa{u^2}$. The nonlinearity strength is set to $\kappa = 0$ (red solid lines with diamond markers), $\kappa = 1$ (blue dashed lines), and $\kappa = 2$ (black solid lines). The coupling between the thermometer and the probe qubit is described by the $XX$ interaction with $\gamma = 0$ [see Eq.~\eqref{eq:000000000000047}]. The energy-gap parameters are chosen as ${\Delta_{\mathcal{P}}} = 0.75{\Delta_{\mathcal{T}}}$ [(a) and (d)], ${\Delta_{\mathcal{P}}} = {\Delta_{\mathcal{T}}}$ [(b) and (e)], and ${\Delta_{\mathcal{P}}} = 1.5{\Delta_{\mathcal{T}}}$ [(c) and (f)], with ${\Delta_{\mathcal{T}}} = 1$. The probe qubit is initially prepared in the thermal equilibrium Gibbs state at inverse temperature $\beta = 1$ [see Eq.~\eqref{eq:000000000000048}], while the thermometer is initialized in its ground state ($a = 1$) [see Eq.~\eqref{eq:000000000000049}].}
\label{fig:FIG0009}
\end{center}
\end{figure*}
%%%%%%%%%%%%%%%%%%%%%%%%%
%%%%%%%%%%%%%%%%%%%%%%%%%
%%%%%%%%%%%%%%%%%%%%%%%%%

In Fig.~\ref{fig:FIG0008}, we show the geometric QSL based on the QFI metric and also the trace speed as functions of the dimensionless parameter $Jt$, for different values of the Gross-Pitaevskii nonlinearity strength $\kappa$. The upper and lower panels correspond to the $XX$ ($\gamma = 0$) and $XY$ ($\gamma = 0.5$) interactions, respectively, with $\kappa = 0,1,2$ from left to right. In particular, we set the energy gap parameters ${\Delta_{\mathcal{P}}} = {\Delta_{\mathcal{T}}}$, with the probe qubit initially prepared in a thermal Gibbs state, while the thermometer is initialized in its ground state. For the $XX$ interaction ($\gamma = 0$), shown in Figs.~\ref{fig:FIG0008}(a),~\ref{fig:FIG0008}(b), and~\ref{fig:FIG0008}(c), both QSL velocities exhibit regular oscillatory behavior as functions of the dimensionless interaction time $Jt$, with recurrent minima and maxima. The QSL based on the QFI metric displays a relatively stable oscillation profile as the nonlinearity strength increases from $\kappa = 0$ to $\kappa = 2$. In contrast, the maximum values of the trace speed decrease progressively with increasing nonlinearity. This suppression indicates that the nonlinear contribution affects the two QSL velocities differently, despite the persistence of their regular temporal structure. A qualitatively distinct response emerges for the $XY$ interaction ($\gamma = 0.5$), shown in Figs.~\ref{fig:FIG0008}(d),~\ref{fig:FIG0008}(e), and~\ref{fig:FIG0008}(f). In this regime, the geometric QSL based on QFI metric develops increasingly pronounced temporal modulations as $\kappa$ increases. 

The comparison between the $XX$ and $XY$ interaction regimes thus reveals that the influence of the Gross-Pitaevskii nonlinearity on the QSL velocities depends strongly on the structure of the thermometer-probe coupling. The observed behavior further demonstrates that the interplay between nonlinearity and anisotropy can substantially modify the geometric properties of the evolution, even for identical energy gaps and the same initial ground-state preparation of the thermometer. We point out that the results presented in Fig.~\ref{fig:FIG0008} for the geometric speed based on the QFI metric are expected to be identical for the WY and KMB metrics. Indeed, since the thermometer is initially prepared in its ground state ($a = 1$), its local dynamics is described by the reduced state ${\rho_{\mathcal{T}}}(t) = (1/2)({\sigma_0^{\mathcal{T}}} + {\vec{\alpha}_{\mathcal{T}}}(t)\cdot{\vec{\sigma}_{\mathcal{T}}})$, for which the vectors ${\vec{\alpha}_{\mathcal{T}}}(t)$ and ${\dot{\vec{\alpha}}_{\mathcal{T}}}(t)$ remain parallel for all $t > 0$. Consequently, the contribution ${\mathcal{Q}^f}(t)$ vanishes irrespective of the contractive metric considered [see Eq.~\eqref{eq:000000000000010}]. Therefore, the geometric QSL reduces to ${v^f_{\text{QSL}}}(t) = \sqrt{\mathcal{C}(t)}$ [see Eqs.~\eqref{eq:000000000000009} and~\eqref{eq:000000000000009}], which depends solely on the term $\mathcal{C}(t)$ which is interpreted as the Fisher-Rao metric.

%%%%%%%%%%%%%%%%%%%%%%%%%%%%%%%%%%%%%%%%%%%%%%%
%%%%%%%%%%%%%%%%%%---SECTION V.B---%%%%%%%%%%%%%%%%%%%%
%%%%%%%%%%%%%%%%%%%%%%%%%%%%%%%%%%%%%%%%%%%%%%%

\subsection{QFI and trace speed}
\label{sec:00000000004B}

\begin{figure*}[!t]
\begin{center}
\includegraphics[scale=0.9]{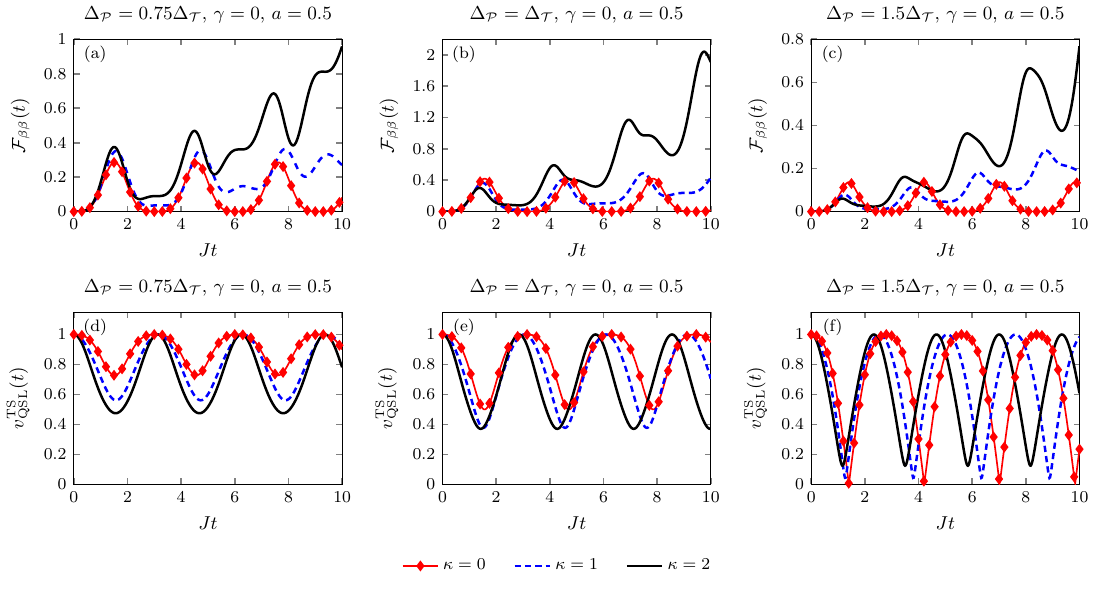}
\caption{(Color online) Quantum Fisher information for temperature, ${\mathcal{F}_{\beta\beta}}$ [(a), (b), and (c)], and quantum speed limit based on the trace speed, $v_{\text{QSL}}^{\text{TS}}$ [(d), (e), and (f)], as functions of the dimensionless parameter $Jt$, for the nonlinear thermometer subject to a Gross-Pitaevskii nonlinearity of the form $g(u) = \kappa{u^2}$. The nonlinearity strength is set to $\kappa = 0$ (red solid lines with diamond markers), $\kappa = 1$ (blue dashed lines), and $\kappa = 2$ (black solid lines). The interaction between the thermometer and the probe qubit is described by the $XX$ coupling, with $\gamma = 0$ [see Eq.~\eqref{eq:000000000000046}]. The energy-gap parameters are chosen as ${\Delta_{\mathcal{P}}} = 0.75{\Delta_{\mathcal{T}}}$ [(a) and (d)], ${\Delta_{\mathcal{P}}} = {\Delta_{\mathcal{T}}}$ [(b) and (d)], and ${\Delta_{\mathcal{P}}} = 1.5{\Delta_{\mathcal{T}}}$ [(c) and (f)], with ${\Delta_{\mathcal{T}}} = 1$. The probe qubit is initially prepared in the thermal equilibrium Gibbs state at inverse temperature $\beta = 1$ [see Eq.~\eqref{eq:000000000000048}], whereas the thermometer is initialized in a coherent superposition state with $a = 0.5$ [see Eq.~\eqref{eq:000000000000049}].}
\label{fig:FIG0010}
\end{center}
\end{figure*}

Here, we investigate the QFI associated with the inverse temperature, ${\mathcal{F}_{\beta\beta}}$, and the trace speed, ${v_{\text{QSL}}^{\text{TS}}}(t)$, for the instantaneous reduced density matrix of the thermometer. These quantities are evaluated using Eqs.~\eqref{eq:000000000000006} and~\eqref{eq:000000000000012}, respectively, in terms of the Bloch vector ${\vec{\alpha}_{\mathcal{T}}}(t) = ({\alpha_{x,0}}(t),{\alpha_{y,0}}(t),{\alpha_{z,0}}(t))$. In Figs.~\ref{fig:FIG0009} and~\ref{fig:FIG0010}, we show the QFI and the trace speed as functions of the dimensionless parameter $Jt$, for the reduced dynamics of thermometer under the influence of a Gross-Pitaevskii nonlinearity. We consider different values of nonlinear strengths and the ratio of energy gap parameters. Importantly, Fig.~\ref{fig:FIG0009} corresponds to the case in which the thermometer initialized in its ground state ($a = 1$), whereas Fig.~\ref{fig:FIG0010} considers an initial coherent superposition ($a = 1/2$).
%%%%%%%%%%%%%%%%%%%%%%%%%
%%%%%%%%%%%%%%%%%%%%%%%%%
%%%%%%%%%%%%%%%%%%%%%%%%%
%%%%%%%%%%%%%%%%%%%%%%%%%
%%%%%%%%%%%%%%%%%%%%%%%%%
%%%%%%%%%%%%%%%%%%%%%%%%%

We begin examining Fig.~\ref{fig:FIG0009}. On the one hand, Figs~\ref{fig:FIG0009}(a),~\ref{fig:FIG0009}(b) and~\ref{fig:FIG0009}(c) reveal a pronounced enhancement in the thermometric sensitivity as the strength of the nonlinearity increases, particularly for $\kappa = 2$. This effect is most significant when ${\Delta_{\mathcal{P}}} < {\Delta_{\mathcal{T}}}$ [see Fig.~\ref{fig:FIG0009}(a)], where the QFI exhibits pronounced peaks, in sharp contrast to the considerably weaker responses observed for $\kappa = 0$ and $\kappa = 1$. For matched energy gap parameters, ${\Delta_{\mathcal{P}}} = {\Delta_{\mathcal{T}}}$ [see Fig.~\ref{fig:FIG0009}(b)], the nonlinear dynamics gives rise to a sequence of enhanced QFI peaks, reaching a maximum value close to unity. We observe a similar behavior when ${\Delta_{\mathcal{P}}} > {\Delta_{\mathcal{T}}}$ [see Fig.~\ref{fig:FIG0009}(c)], although the maximum QFI remains below unity. 

On the other hand, Figs.~\ref{fig:FIG0009}(d),~\ref{fig:FIG0009}(e) and~\ref{fig:FIG0009}(f) show that the dependence of the trace speed on the nonlinear strength is strongly conditioned by the relative energy gaps parameters. For ${\Delta_{\mathcal{P}}} < {\Delta_{\mathcal{T}}}$ [see Fig.~\ref{fig:FIG0009}(d)] and ${\Delta_{\mathcal{P}}} = {\Delta_{\mathcal{T}}}$ [see Fig.~\ref{fig:FIG0009}(e)], increasing $\kappa$ generally reduces the oscillation maxima compared to the linear regime. Conversely, for ${\Delta_{\mathcal{P}}} > {\Delta_{\mathcal{T}}}$ [see Fig.~\ref{fig:FIG0009}(f)], the nonlinear configurations yield larger maxima, approaching unity, indicating a markedly different dynamical response. The recurrent oscillations further reveal the nonuniform temporal behavior of the trace-speed-based quantity throughout the evolution of the two-qubit system.

Next, we address the details in Fig.~\ref{fig:FIG0010}. On the one hand, Figs.~\ref{fig:FIG0010}(a),~\ref{fig:FIG0010}(b) and~\ref{fig:FIG0010}(c) show that QFI is enhanced by increasing the nonlinearity strength, although the magnitude of this enhancement depends markedly on the energy gap configuration. For ${\Delta_{\mathcal{P}}} < {\Delta_{\mathcal{T}}}$ [Fig.~\ref{fig:FIG0010}(a)], both cases $\kappa = 0$ and $\kappa = 1$ exhibit relatively regular oscillations, whereas $\kappa = 2$ produces a progressive amplification of the QFI, with increasingly pronounced maxima at later times. A similar effect occurs for matched energy gap parameters, ${\Delta_{\mathcal{P}}} = {\Delta_{\mathcal{T}}}$ [Fig.~\ref{fig:FIG0010}(b)], where the QFI for $\kappa = 2$ increases markedly throughout the evolution, reaching larger values than those obtained for $\kappa = 0$ and $\kappa = 1$. For ${\Delta_{\mathcal{P}}} > {\Delta_{\mathcal{T}}}$ [Fig.~\ref{fig:FIG0010}(c)], the QFI exhibits comparatively smaller magnitudes, even though the nonlinear contribution still produces a clear enhancement at longer times. In this configuration, the progressive amplification of the maxima for $\kappa = 2$ is accompanied by a less pronounced response for $\kappa = 1$, while the linear regime retains relatively small and recurrent oscillations. These results further reveal that the local minima of the QFI become increasingly pronounced as the nonlinearity strength increases, in stark contrast to the behavior observed in Figs.~\ref{fig:FIG0009}(a),~\ref{fig:FIG0009}(b) and~\ref{fig:FIG0009}(c). This indicates that increasing the nonlinearity enhances the temperature sensitivity of the thermometer, as quantified by the QFI, even at non-optimal interrogation times.

On the other hand, Figs.~\ref{fig:FIG0010}(d),~\ref{fig:FIG0010}(e) and~\ref{fig:FIG0010}(f) show that the trace speed presents an oscillatory behavior with a distinct dependence on both the nonlinearity strength and the energy-gap configuration. For ${\Delta_{\mathcal{P}}} < {\Delta_{\mathcal{T}}}$ [Fig.~\ref{fig:FIG0010}(d)], the three curves display relatively regular oscillations, with the nonlinear dynamics modifying primarily the depth and, to a lesser extent, the temporal position of the minima. For ${\Delta_{\mathcal{P}}} = {\Delta_{\mathcal{T}}}$ [Fig.~\ref{fig:FIG0010}(e)], the oscillatory behavior is also preserved, although the minima become more pronounced and the different nonlinear regimes exhibit distinguishable temporal profiles. For ${\Delta_{\mathcal{P}}} > {\Delta_{\mathcal{T}}}$ [Fig.~\ref{fig:FIG0010}(f)], trace speed reaches values close to zero at several instants, particularly for $\kappa = 0$ and $\kappa = 1$. Importantly, the comparison between the upper and lower panels shows that the enhancement of thermometric sensitivity does not entail a corresponding uniform increase in the trace speed. In particular, the pronounced growth of ${\mathcal{F}_{\beta\beta}}(t)$ for $\kappa = 2$ is not accompanied by a systematic increase in ${v_{\text{QSL}}^{\text{TS}}}(t)$, demonstrating that enhanced parameter distinguishability and dynamical speed are distinct characteristics of the evolution.

Overall, the results in Figs.~\ref{fig:FIG0009} and~\ref{fig:FIG0010} suggest that the substantial enhancement of the QFI does not ne\-cessa\-ri\-ly coincide with an increase in the trace speed based QSL quantity. In fact, we observe that the metrological enhancement induced by the nonlinearity depends strongly on the energy gap parameters mismatch, the initial state preparation, and the interrogation time. The results show that the nonlinear contribution does not merely rescale the thermometric response, but substantially modifies its temporal profile and magnitude, suggesting that an appropriate combination of nonlinear strength and energy-gap configuration can be exploited to enhance temperature estimation.

%%%%%%%%%%%%%%%%%%%%%%%%%%%%%%%%%%%%%%%%%%%%%%%
%%%%%%%%%%%%%%%%%%---CONCLUSIONS---%%%%%%%%%%%%%%%%%%
%%%%%%%%%%%%%%%%%%%%%%%%%%%%%%%%%%%%%%%%%%%%%%%

\section{Conclusions}
\label{sec:00000000005}

In this work, we have investigated the interplay between thermometric precision and geometric quantum speed limits in single-qubit and two-qubit systems undergoing nonlinear dynamics governed by a Gross-Pitaevskii-type nonlinearity. By considering QSL velocities associated with the quantum Fisher information, Wigner-Yanase, and Kubo-Mori-Bogoliubov metrics, alongside the trace speed, we have established a comprehensive geometric characterization of the dynamical evolution. From the metrological perspective, we have employed the quantum Fisher information to quantify the distinguishability of quantum states corresponding to different inverse temperatures, thereby determining the ultimate precision attainable in thermometric estimation through the quantum Cram\'{e}r-Rao bound. Taken together, our results reveal how nonlinear quantum dynamics connects the geometric structure of state evolution with the information-theoretic limits of thermometric precision. In particular, they highlight the Gross-Pitaevskii-type nonlinearity as a tunable resource for enhancing thermometric precision and controlling the speed of quantum evolution.

For the nonlinear dynamics of a single-qubit state, we find that increasing the nonlinearity substantially enhances both the magnitude and the temporal modulation of the QSL velocities, demonstrating its influence on the rate and geometric structure of quantum evolution. The different QSL velocities exhibit a well-defined hierarchy, with those associated with the quantum Fisher information metric and the trace speed velocity remaining identical irrespective of the nonlinearity strength. Regarding thermometric performance, the quantum Fisher information with respect to temperature vanishes in the low-temperature regime for nonlinear stationary equilibrium states and approaches a common asymptotic value in the high-temperature limit, independently of the nonlinearity strength. Remarkably, the nonlinearity enhances thermometric precision only below a critical crossover temperature, whereas above this threshold the linear dynamics yields higher precision. This crossover reveals a fundamental temperature dependence in the metrological usefulness of nonlinear dynamics, demonstrating that stronger nonlinearity does not necessarily translate into enhanced thermometric precision.

We have also investigated quantum thermometry and geometric QSLs in a coupled two-qubit system comprising a nonlinear thermometer interacting with a probe qubit. By incorporating a Gross-Pitaevskii-type nonlinear contribution into the thermometer Hamiltonian, we have explored the combined effects of the nonlinear strength, energy gap parameters, initial state preparation, anisotropy of the interqubit $XY$ interaction on the system dynamics and its associated geometric QSLs. Our results show that the temporal profiles of the QSL velocities are highly sensitive to these parameters, which modify their oscillatory behavior and the positions of the characteristic extrema. Furthermore, comparisons among the different prescriptions reveal that the geometric characterization of quantum evolution depends nontrivially on the underlying metric. Regarding thermometric performance, we find that the quantum Fisher information associated with inverse temperature estimation can be substantially enhanced by increasing the nonlinearity, although the resulting precision also depends on the energy-gap mismatch between the thermometer and probe, the interrogation time, and the initial state of the thermometer. Notably, for $\kappa = 2$, the enhancement of the QFI is not accompanied by a systematic increase in the trace speed QSL, and in some configurations the two quantities even exhibit opposite responses to changes in the nonlinearity. Overall, our findings identify the nonlinear strength, interaction anisotropy, and energy-gap mismatch as complementary control parameters for tailoring quantum dynamics and optimizing thermometric performance.

We emphasize that our results provide a broader perspective on the interplay between nonlinearity, QSLs, and metrological precision than that addressed in Refs.~\cite{Deffner_2025,Deffner2025GPQubits}, which focused on the trace speed dynamics in nonlinear two-qubit systems with $XX$ coupling. In particular, our analysis establishes that (i) the geometric speed of single-qubits exceeds the trace speed, irrespective of the nonlinear strength, while the latter coincides with the QFI-based geometric speed; (ii) for nonlinear stationary equilibrium single-qubit states, the metrological advantage is temperature-dependent, and increasing the nonlinear strength does not necessarily enhance estimation precision; and (iii) in two-qubit systems, temperature precision and geometric QSLs are jointly governed by the nonlinear strength, coupling anisotropy, and energy-gap configuration. 

Our findings thus extend the scope of previous investigations in Refs.~\cite{Deffner_2025,Deffner2025GPQubits} by establishing a broader framework for understanding the complementary roles of geometric QSLs and quantum Fisher information in nonlinear quantum thermometry. Whereas the QFI quantifies the sensitivity of quantum states to temperature variations, geometric QSLs captures distinct geometric aspects of their dynamical evolution. Importantly, our finds show that these two properties are not necessarily correlated, i.e., enhanced thermometric sensitivity does not necessarily entail faster quantum evolution, just as increasing the nonlinearity does not guarantee improved temperature estimation. This distinction underscores the importance of jointly considering dynamical and metrological properties when assessing the performance of nonlinear quantum systems. An interesting direction for future research is to investigate whether optimal control of the nonlinear strength and interrogation time can exploit this interplay, particularly in the presence of environmental correlations and non-Markovian effects, as well as in multi-qubit and many-body quantum probes.

%%%%%%%%%%%%%%%%%%%%%%%%%%%%%%%%%%%%%%%%%%%%%%%
%%%%%%%%%%%%%%%%---ACKNOWLEDGEMENTS---%%%%%%%%%%%%%%%%
%%%%%%%%%%%%%%%%%%%%%%%%%%%%%%%%%%%%%%%%%%%%%%%

\begin{acknowledgments}
This work was supported by the Brazilian ministries MEC and MCTIC, and the Brazilian funding agencies CNPq, and Coordena\c{c}\~{a}o de Aperfei\c{c}oamento de Pessoal de N\'{i}vel Superior--Brasil (CAPES) (Finance Code 001). D. P. P. would like to acknowledge the Funda\c{c}\~{a}o de Amparo \`{a} Pesquisa e ao Desenvolvimento Cient\'{i}fico e Tecnol\'{o}gico do Maranh\~{a}o (FAPEMA) (Edital Acordo de Coopera\c{c}\~{a}o T\'{e}cnica - Bolsas Produtividade em Pesquisa Estaduais FAPEMA/CNPq, Grant No.~PQ-C-12651/25). During the preparation of this work, the authors used ChatPT (OpenAI) to assist with technical details of sol\-ving the Weierstrass differential equation. The authors take full responsibility for the content of this manuscript.
\end{acknowledgments}

%%%%%%%%%%%%%%%%%%%%%%%%%%%%%%%%%%%%%%%%%%%%%%%
%%%%%%%%%%%%%%%%---DATA AVAILABILITY---%%%%%%%%%%%%%%%%%%
%%%%%%%%%%%%%%%%%%%%%%%%%%%%%%%%%%%%%%%%%%%%%%%

\section*{Data Availability}

The data that support the findings of this article are not publicly available. The data are available from the authors upon reasonable request.

%%%%%%%%%%%%%%%%%%%%%%%%%%%%%%%%%%%%%%%%%%%%%%%
%%%%%%%%%%%%%%%%%%%%%%%%%%%%%%%%%%%%%%%%%%%%%%%
%%%%%%%%%%%%%%%%%%---APPENDIX---%%%%%%%%%%%%%%%%%%%%%
%%%%%%%%%%%%%%%%%%%%%%%%%%%%%%%%%%%%%%%%%%%%%%%
%%%%%%%%%%%%%%%%%%%%%%%%%%%%%%%%%%%%%%%%%%%%%%%
%\clearpage
%\pagebreak
%\widetext
%\begin{center}
%\textbf{\large Supplemental Materials}
%\end{center}
%%%%%%%%%% Merge with supplemental materials %%%%%%%%%%
%%%%%%%%%% Prefix a "S" to all equations, figures, tables and reset the counter %%%%%%%%%%
\setcounter{equation}{0}
\setcounter{table}{0}
\setcounter{section}{0}
\numberwithin{equation}{section}
\makeatletter
\renewcommand{\thesection}{\Alph{section}} 
%%%%%%%%%%%%%%%%%%%%%%%%%%%%
\renewcommand{\thesubsection}{\Alph{section}.\arabic{subsection}}
\def\@gobbleappendixname#1\csname thesubsection\endcsname{\Alph{section}.\arabic{subsection}}
%\renewcommand{\p@subsection}{\@gobbleappendixname}
%%%%%%%%%%%%%%%%%%%%%%%%%%%%%
\renewcommand{\theequation}{\Alph{section}\arabic{equation}}
\renewcommand{\thefigure}{\arabic{figure}}
\renewcommand{\bibnumfmt}[1]{[#1]}
\renewcommand{\citenumfont}[1]{#1}
%\renewcommand{\thefigure}{S\arabic{figure}}
%\renewcommand{\bibnumfmt}[1]{[S#1]}
%\renewcommand{\citenumfont}[1]{S#1}
%%%%%%%%%% Prefix a "S" to all equations, figures, tables and reset the 
%counter (for example, \cite{S_RefA}) %%%%%%%%%%

\section*{Appendix}

%%%%%%%%%%%%%%%%%%%%%%%%%%%%%%%%%%
%%%%%%%%%%%%%%%%%%%%%%%%%%%%%%%%%%
%%%%%%%%%%%%%%%%%%%%%%%%%%%%%%%%%%
%%%%%%%%%%%%---APPENDIX A---%%%%%%%%%%%%%
%%%%%%%%%%%%%%%%%%%%%%%%%%%%%%%%%%
%%%%%%%%%%%%%%%%%%%%%%%%%%%%%%%%%%
%%%%%%%%%%%%%%%%%%%%%%%%%%%%%%%%%%

\section{Effective Gross-Pitaevskii equation for single-qubits}
\label{sec:0000000000A}

In this Appendix, we briefly derive the nonlinear Gross-Pitaevskii contribution to the single-qubit dynamics by employing the mean-field approximation for a many-body system. We consider a one-dimensional chain of $N$ spin-$1/2$ particles and denote the Hilbert space of the composite system by ${\mathcal{H}^N} = {\bigotimes_{l = 1}^N}{\mathcal{H}_l}$. The time-independent Hamiltonian of the many-body system is given by~\cite{10.1093/acprof:oso/9780199213900.001.0001,Kochmański_2013}
\begin{equation}
\label{eq:00000000A1}
{H_N} = \frac{\Delta}{2}{\sum_{j = 1}^N}{\sigma_j^z} + \frac{\kappa}{4N}{\sum_{j \neq l}^N}{\sigma_j^z}{\sigma_l^z} ~,
\end{equation}
where the first term accounts the bare Hamiltonian of the particles, while the second describes an all-to-all interaction between the spins, whose strength scales inversely with the number of sites. Here, $\Delta$ denotes the energy-gap parameter, and $\kappa$ characterizes the interaction strength between the spins. 

We consider the many-body system initially prepared in the separable state ${\rho_N}(0) = {\rho^{\otimes N}}(0)$, where $\rho(0)$ denotes the initial state of a single site of the chain. The system is assumed to be isolated, and its unitary evolution is governed by the von-Neumann equation, $(d/dt){\rho_N}(t) = -i[{H_N},{\rho_N}(t)]$, where ${\rho_N}(t)$ is the instantaneous state of the composite system. The local nonunitary dynamics of a single site can be obtained by tracing out the remaining $N - 1$ spins, yielding
\begin{equation}
\label{eq:00000000A2}
\frac{d}{dt}{\rho}(t) = - i{\text{Tr}_{N - 1}}([{H_N},{\rho_N}(t)]) ~,
\end{equation}
where ${\rho}(t) ={\text{Tr}_{N - 1}}({\rho_N}(t))$ denotes the reduced density matrix of a single spin. We now investigate Eq.~\eqref{eq:00000000A2} within the mean-field approximation, under which the instantaneous state of the many-body system is assumed to remain approximately uncorrelated at all times, such that ${\rho_N}(t) \approx {\rho^{\otimes N}}(t)$~\cite{10.1093/acprof:oso/9780199213900.001.0001}. More specifically, this approximation assumes that all particles exhibit identical mean-field dynamics, while correlations between different sites are neglected~\cite{Spohn1980}. Within this framework, Eq.~\eqref{eq:00000000A2} becomes
\begin{align}
\label{eq:00000000A3}
i\frac{d}{dt}{\rho}(t) &= \frac{\Delta}{2}[{\sigma_j^z},{\rho}(t)] +\frac{\kappa}{2} {\langle{\sigma_l^z}\rangle_{\rho(t)}} [{\sigma_j^z},{\rho}(t)] \nonumber \\
&= \left[\frac{\Delta}{2}{\sigma_j^z} + \frac{\kappa}{2}\left(\mathbb{I} + {\langle{\sigma_l^z}\rangle_{\rho(t)}}{\sigma_j^z}\right),\rho(t)\right] ~,
\end{align}
where we define the expectation value ${\langle{\bullet}\rangle_{\rho(t)}} = \text{Tr}({\bullet}\rho(t))$ with respect to the single-site state $\rho(t)$. We note that the addition of a term proportional to the identity operator in Eq.~\eqref{eq:00000000A3} does not affect the commutator and merely shifts the energy spectrum. Accordingly, the effective Hamiltonian can be identified as
\begin{equation}
\label{eq:00000000A4}
{H_{\text{eff}}} = \frac{\Delta}{2}{\sigma_z} + \frac{\kappa}{2}(\mathbb{I} + {\langle{\sigma_z}\rangle_{\rho(t)}}{\sigma_z}) ~,
\end{equation}
where we adopt the notation $\sigma_{j,l}^z \rightarrow {\sigma_z}$, with ${\sigma_z}|{\ell}\rangle = {(-1)^{\ell}}|{\ell}\rangle$, for $\ell \in \{0,1\}$, and $\{|0\rangle,|1\rangle\}$ denotes the computational basis. We express the time-dependent single-qubit state in its Bloch representation as $\rho(t) = (1/2)(\mathbb{I} + \vec{\alpha}(t)\cdot\vec{\sigma})$, where $\vec{\alpha}(t) = ({\alpha_x}(t),{\alpha_y}(t),{\alpha_z}(t))$ and $\vec{\sigma} = ({\sigma_x},{\sigma_y},{\sigma_z})$. In this case, the expectation value of $\sigma_z$ is given by ${\langle{\sigma_z}\rangle_{\rho(t)}} = {\alpha_z}(t)$, and the effective Hamiltonian can be written as ${H_{\text{eff}}} = {H_0} + K(t)$, where ${H_0} = (\Delta/2){\sigma_z}$ is the bare effective Hamiltonian, and 
\begin{align}
\label{eq:00000000A5}
K(t) &= \frac{\kappa}{2}(\mathbb{I} + {\alpha_z}(t){\sigma_z}) \nonumber\\
&= \frac{\kappa}{2}{\sum_{\ell = 0,1}} \, \left(1 + {(-1)^{\ell}}{\alpha_z}(t)\right)|{\ell}\rangle\langle{\ell}| 
\end{align} 
describes a nonlinear contribution, thereby recovering Eq.~\eqref{eq:000000000000016}.

%%%%%%%%%%%%%%%%%%%%%%%%%%%%%%%%%%
%%%%%%%%%%%%%%%%%%%%%%%%%%%%%%%%%%
%%%%%%%%%%%%%%%%%%%%%%%%%%%%%%%%%%
%%%%%%%%%%%%---APPENDIX B---%%%%%%%%%%%%%
%%%%%%%%%%%%%%%%%%%%%%%%%%%%%%%%%%
%%%%%%%%%%%%%%%%%%%%%%%%%%%%%%%%%%
%%%%%%%%%%%%%%%%%%%%%%%%%%%%%%%%%%

\section{Analytical solution of the nonlinear single-qubit dynamics}
\label{sec:0000000000B}

In this Appendix, we present analytical solutions to the set of coupled nonlinear differential equations for single-qubit states, introduced in Sec.~\ref{sec:00000000003}. We show that these equations can be combined and reduced to a Weierstrass differential equation. For completeness, we begin by recalling the nonlinear equations
\begin{align}
\label{eq:00000000B1}
{\dot{\alpha}_x}(t) &= - [2\Delta + \kappa{\alpha_z}(t)]{\alpha_y}(t) ~,\\
\label{eq:00000000B2}
{\dot{\alpha}_y}(t) &= [2\Delta + \kappa{\alpha_z}(t)]{\alpha_x}(t) - 2J{\alpha_z}(t) ~,\\
\label{eq:00000000B3}
{\dot{\alpha}_z}(t) &= 2J{\alpha_y}(t) ~.
\end{align}
The corresponding initial conditions, specified at time $t = 0$, are given by
\begin{align}
\label{eq:00000000B4}
{\alpha_x}(0) &= - \frac{J}{\sqrt{{J^2} + {\Delta^2}}}\tanh\left(\beta\sqrt{{J^2} + {\Delta^2}}\right) ~, \\
\label{eq:00000000B5}
{\alpha_y}(0) &= 0 ~, \\
\label{eq:00000000B6}
{\alpha_z}(0) &= - \frac{\Delta}{\sqrt{{J^2} + {\Delta^2}}}\tanh\left(\beta\sqrt{{J^2} + {\Delta^2}}\right)  ~.
\end{align}
We begin by showing that the system of nonlinear differential equations admits two conserved quantities. The first conserved quantity, denote by $C_1^2$, is given by the squared Euclidean norm of  the Bloch vector $\vec{\alpha}(t) = ({\alpha_x}(t),{\alpha_y}(t),{\alpha_z}(t))$, namely,
\begin{equation}
\label{eq:00000000B7}
{C_1^2} := {\alpha^2_x}(t) + {\alpha^2_y}(t) + {\alpha^2_z}(t) ~.
\end{equation}
To verify that Eq.~\eqref{eq:00000000B7} is a conserved quantity, we take its time-derivative as follows
\begin{equation}
\label{eq:00000000B8}
\frac{d{C_1^2}}{dt} = 2\left({\alpha_x}(t){\dot{\alpha}_x}(t) + {\alpha_y}(t){\dot{\alpha}_y}(t) + {\alpha_z}(t){\dot{\alpha}_z}(t)\right) ~.
\end{equation}
Thus, substituting Eqs.~\eqref{eq:00000000B1},~\eqref{eq:00000000B2}, and~\eqref{eq:00000000B3} into Eq.~\eqref{eq:00000000B8}, we readily obtain
\begin{equation}
\label{eq:00000000B9}
\frac{d{C_1^2}}{dt} = 0 ~,
\end{equation}
which establishes that ${C_1^2}$ is a conserved quantity, remaining constant throughout the nonlinear dynamics. This is expected since the nonlinear two-level system evolves unitarily, thereby preserving the purity of the single-qubit state and, consequently, the radius of the Bloch sphere. Furthermore, the value of $C_1^2$ is entirely determined by the initial conditions of the system. Indeed, evaluating Eq.~\eqref{eq:00000000B7} at $t = 0$ and using Eqs.~\eqref{eq:00000000B4},~\eqref{eq:00000000B5}, and~\eqref{eq:00000000B6}, we obtain
\begin{equation}
\label{eq:00000000B10}
{C^2_1} = {\tanh^2}\left(\beta\sqrt{{J^2} + {\Delta^2}} \,\right) ~.
\end{equation}

The derivation of the second conserved quantity, $C_2$, is somewhat more involved. From Eq.~\eqref{eq:00000000B3}, one finds ${\alpha_y}(t) = {\dot{\alpha}_z}(t)/2J$. Thus, substituting this relation into Eq.~\eqref{eq:00000000B1}, we find
\begin{equation}
\label{eq:00000000B11}
{\dot{\alpha}_x}(t) + \frac{\Delta}{J}{\dot{\alpha}_z}(t) + \frac{\kappa}{2J}{\alpha_z}(t){\dot{\alpha}_z}(t) = 0 ~.
\end{equation}
The left-hand side of Eq.~\eqref{eq:00000000B10} can be readily expressed as the time-derivative of the quantity as follows
\begin{align}
\label{eq:00000000B12}
{C_2} := {\alpha_x}(t) + \frac{\Delta}{J}{\alpha_z}(t) + \frac{\kappa}{4J}{\alpha^2_z}(t)  ~,
\end{align}
which, in turn, must satisfy $d{C_2}/dt = 0$, thereby ensuring its conservation throughout the dynamics. Its value can be determined from the initial conditions specified in Eqs.~\eqref{eq:00000000B4},~\eqref{eq:00000000B5}, and~\eqref{eq:00000000B6}. Thus, evaluating ${C_2}$ at $t = 0$, we obtain
\begin{align}
\label{eq:00000000B13}
{C_2} &= - \frac{\sqrt{{J^2} + {\Delta^2}}}{J}\tanh\left(\beta\sqrt{{J^2} + {\Delta^2}}\right) \nonumber\\
&+ \frac{\kappa{\Delta^2}}{4J({J^2} + {\Delta^2})}{\tanh^2}\left(\beta\sqrt{{J^2} + {\Delta^2}}\right) ~.
\end{align}

We now proceed to obtain the exact solution of the dynamics. To this end, we recall that ${\alpha_y}(t) = {\dot{\alpha}_z}(t)/2J$ [see Eq.~\eqref{eq:00000000B3}], and ${\alpha_x}(t) = {C_2} - ({\Delta}/{J}){\alpha_z}(t) - ({\kappa}/{4J}){\alpha^2_z}(t)$ [see Eq.~\eqref{eq:00000000B12}]. Substituting these expressions into Eq.~\eqref{eq:00000000B3} and performing some algebraic manipulations, we arrive at
\begin{equation}
\label{eq:00000000B14}
{\dot{\alpha}^2_z}(t) = G({\alpha_z}(t)) ~,
\end{equation}
where we introduce the auxiliary function
\begin{align}
\label{eq:00000000B15}
G(v) &= - \frac{\kappa^2}{4}{v^4} - 2\kappa\Delta{v^3} + 2[{\kappa}{J}{C_2} - 2({J^2} + {\Delta^2})]{v^2} \nonumber\\
&+ 8\Delta{J}{C_2}v + 4{J^2}({C_1^2} - {C_2^2}) ~.
\end{align}
We note that $G(v)$ is a fourth-degree polynomial whose roots lie in the complex plane. In particular, one can verify that $G({\alpha_z}(0)) = 0$, indicating that the initial value ${\alpha_z}(0)$ [see Eq.~\eqref{eq:00000000B6}] corresponds to one of its roots. Accordingly, $G(v)$ can be conveniently expressed as a Taylor expansion about one of its roots, yielding
\begin{equation}
\label{eq:00000000B16}
G(v) = {\sum_{n = 1}^4}{q_n}{(v - r)^n} ~,
\end{equation}
where we have used the fact that $G(r) = 0$, since $r$ is a root of $G(v)$. The expansion coefficients, defined as ${q_n} \equiv {q_n}(r) := (1/n!)({d^n}/{d{r^n}})G(r)$, are explicitly given by
\begin{align}
\label{eq:00000000B17}
{q_1} &= 8\Delta{J}{C_2} + 4[{\kappa}J{C_2} - 2({J^2} + {\Delta^2})]r \nonumber\\
&- 6\kappa\Delta{r^2} - {\kappa^2}{r^3} ~,\\
\label{eq:00000000B18}
{q_2} &= 2[{\kappa}J{C_2} - 2({J^2} + {\Delta^2})] - 6\kappa\Delta{r} - \frac{3}{2}{\kappa^2}{r^2} ~,\\
\label{eq:00000000B19}
{q_3} &= - 2\kappa\Delta - {\kappa^2}r ~,\\
\label{eq:00000000B20}
{q_4} &= - \frac{\kappa^2}{4} ~,
\end{align}
which depend on the root $r$ of the polynomial $G(v)$, as well as on the parameters $\Delta$, $J$, $\beta$, and $\kappa$ that characterize the nonlinear two-level system.

Next, we introduce the parameterization as follows
\begin{equation}
\label{eq:00000000B21}
w(t) = \frac{{q_2}}{12} + \frac{{q_1}}{4\left({\alpha_z}(t) - r\right)} ~,
\end{equation}
which is valid for all $r\in\mathbb{C}\setminus\{{\alpha_z}(0)\}$. Inverting this relation to express ${\alpha_z}(t)$ as a function of $r$, we obtain
\begin{equation}
\label{eq:00000000B22}
{\alpha_z}(t) = r + \frac{3{q_1}}{12w(t) - {q_2}}  ~.
\end{equation}
The corresponding time-derivative is given by
\begin{equation}
\label{eq:00000000B23}
{\dot{\alpha}_z}(t) = - \frac{36 {q_1}\dot{w}(t)}{\left(12w(t) - {q_2}\right)^2} ~.
\end{equation}
Hence, substituting Eqs.~\eqref{eq:00000000B16},~\eqref{eq:00000000B22}, and~\eqref{eq:00000000B23} into Eq.~\eqref{eq:00000000B14}, we obtain the standard Weierstrass differential equation as follows
\begin{equation}
\label{eq:00000000B24}
{\dot{w}^2}(t) = 4{w^3}(t) - {g_2}w(t) - {g_3} ~,
\end{equation}
with the invariants $g_2$ and $g_3$ given by
\begin{align}
\label{eq:00000000B25}
{g_2} &:= \frac{1}{12}({q^2_2} - 3{q_1}{q_3}) ~,\\
\label{eq:00000000B26}
{g_3} &:= \frac{1}{48}{q_1}{q_2}{q_3} - \frac{1}{16}{q_1^2}{q_4} - \frac{1}{216}{q_2^3} ~.
\end{align}

The solution to Eq.~\eqref{eq:00000000B24} is given by
\begin{equation}
\label{eq:00000000B27}
w(t) = \wp(t - {t_*}) ~,
\end{equation}
where $\wp$ denotes the Weierstrass elliptic function~\cite{Abramowitz1964}. The Weierstrass function is even, $\wp(-t) = \wp(t)$, whereas its derivative is odd, satisfying $\dot{\wp}(-t) = -\dot{\wp}(t)$. The three nonzero half-periods, namely ${a_1}$, ${a_2}$ and ${a_3} = {a_1} + {a_2}$, are zeros of the derivative of the Weierstrass function, i.e., $\dot{\wp}({a_1}) = \dot{\wp}({a_2}) = \dot{\wp}({a_3}) = 0$. At these points, the corresponding values of the elliptic function satisfy the identity $\wp({a_1}) + \wp({a_2}) + \wp({a_3}) = 0$. Furthermore, $\wp(t)$ is a doubly periodic meromorphic function with periods $2{a_1}$ and $2{a_2}$, and its derivative exhibits the same periodicity, namely, $\wp(t + 2{a_l}) = \wp(t)$ and $\dot{\wp}(t + 2{a_l}) = \dot{\wp}(t)$, for $l = \{1,2\}$. The modular discriminant associated with Eq.~\eqref{eq:00000000B24} is given by ${g^3_2} - 27{g_3^2}$. For the Weierstrass function $\wp$ to define a genuine, non-degenerate elliptic function, this discriminant must be nonzero. Further details on the properties of the Weierstrass elliptic function can be found in Refs.~\cite{Lawden_D_F,DLMF,Whittaker_Watson}.

The general solution for ${\alpha_z}(t)$ is therefore given by
\begin{equation}
\label{eq:00000000B28}
{\alpha_z}(t) = r + \frac{3{q_1}}{12\wp(t - {t_*}) - {q_2}}  ~,
\end{equation}
while its time-derivative becomes
\begin{equation}
\label{eq:00000000B29}
{\dot{\alpha}_z}(t) = - \frac{36 {q_1} \dot{\wp}(t - {t_*})}{\left(12\wp(t - {t_*}) - {q_2}\right)^2}  ~.
\end{equation}
The remaining coefficients are given by 
\begin{align}
\label{eq:00000000B30}
{\alpha_x}(t) &= {C_2} - \frac{\Delta}{J}\left(1 + \frac{3\kappa{q_1}}{4\Delta\left(12\wp(t - {t_*}) - {q_2}\right)} \right.\nonumber\\
&\left. + \frac{\kappa{r}}{4\Delta} \right)\left(r + \frac{3{q_1}}{12\wp(t - {t_*}) - {q_2}} \right) ~,\\
\label{eq:00000000B31}
{\alpha_y}(t) &= - \frac{18 {q_1} \dot{\wp}(t - {t_*})}{J\left(12\wp(t - {t_*}) - {q_2}\right)^2} ~.
\end{align}

The parameter $t_*$ corresponds to one the three half-periods of the Weierstrass elliptic function. In parti\-cu\-lar, it is determined by the initial conditions through the Weierstrass elliptic function and its time-derivative, evaluated at $t = 0$, namely, $w(0) = \wp(- {t_*})$ and $\dot{w}(0) = \dot{\wp}(- {t_*})$, respectively. In particular, from Eq.~\eqref{eq:00000000B22}, one obtains
\begin{equation}
\label{eq:00000000B32}
\wp(- {t_*}) = \frac{{q_2}}{12} + \frac{{q_1}}{4\left({\alpha_z}(0) - r\right)} ~,
\end{equation}
while Eq.~\eqref{eq:00000000B23} implies that
\begin{align}
\label{eq:00000000B33}
\dot{\wp}(- {t_*}) &= - \frac{{\dot{\alpha}_z}(0)}{36{q_1}}{\left(12w(0) - {q_2}\right)^2} \nonumber\\
&= 0 ~,
\end{align}
where we have used that ${\dot{\alpha}_z}(0) = 2J{\alpha_y}(0) = 0$, since ${\alpha_y}(0) = 0$ is fixed by the initial conditions [see Eqs.~\eqref{eq:00000000B3} and~\eqref{eq:00000000B5}]. Therefore, the parameter $t_*$ is obtained by identifying the half-period that simultaneously satisfies Eqs.~\eqref{eq:00000000B32} and~\eqref{eq:00000000B33}.

%%%%%%%%%%%%%%%%%%%%%%%%%%%%%%%%%%
%%%%%%%%%%%%%%%%%%%%%%%%%%%%%%%%%%
%%%%%%%%%%%%%%%%%%%%%%%%%%%%%%%%%%
%%%%%%%%%%%%---APPENDIX C---%%%%%%%%%%%%%
%%%%%%%%%%%%%%%%%%%%%%%%%%%%%%%%%%
%%%%%%%%%%%%%%%%%%%%%%%%%%%%%%%%%%
%%%%%%%%%%%%%%%%%%%%%%%%%%%%%%%%%%

\section{Solving the dynamics for two-qubits}
\label{sec:0000000000C}

%%%%%%%%%%%%%%%%%%%%%%%%%%%%%%%%%%
%%%%%%%%%%%%%%%%%%%%%%%%%%%%%%%%%%
%%%%%%%%%%%%%%%%%%%%%%%%%%%%%%%%%%
%%%%%%%%%%%%---APPENDIX C.1---%%%%%%%%%%%%
%%%%%%%%%%%%%%%%%%%%%%%%%%%%%%%%%%
%%%%%%%%%%%%%%%%%%%%%%%%%%%%%%%%%%
%%%%%%%%%%%%%%%%%%%%%%%%%%%%%%%%%%

\subsection{General case}
\label{sec:0000000000C1}

In the following, we present the equations of motion for the coefficients ${\alpha_{j,l}}(t)$ related to the two-qubit state of the composite system comprising the thermometer and the probe qubit. We found the following differential equations
\begin{align}
\label{eq:00000000C1}
{\dot{\alpha}_{0,0}}(t) &= 0 ~, \\
\label{eq:00000000C2}
{\dot{\alpha}_{0,x}}(t) &= -2{\Delta_{\mathcal{P}}}{\alpha_{0,y}}(t) + J(1 - \gamma){\alpha_{y,z}}(t) ~, \\
\label{eq:00000000C3}
{\dot{\alpha}_{0,y}}(t) &= 2{\Delta_{\mathcal{P}}}{\alpha_{0,x}}(t) - J(1 + \gamma){\alpha_{x,z}}(t) ~, \\
\label{eq:00000000C4}
{\dot{\alpha}_{0,z}}(t) &= J\left[(1 + \gamma){\alpha_{x,y}}(t) - (1 - \gamma){\alpha_{y,x}}(t)\right] ~,
\end{align}
and
\begin{align}
\label{eq:00000000C5}
&{\dot{\alpha}_{x,0}}(t) = - \left(2{\Delta_{\mathcal{T}}} + \kappa{\alpha_{z,0}}\right){\alpha_{y,0}}(t) \nonumber\\
&+ J(1 - \gamma){\alpha_{z,y}}(t) ~, \\
\label{eq:00000000C6}
&{\dot{\alpha}_{x,x}}(t) = - \left(2{\Delta_{\mathcal{T}}} + \kappa{\alpha_{z,0}}(t)\right){\alpha_{y,x}}(t) \nonumber\\
&- 2{\Delta_{\mathcal{P}}}{\alpha_{x,y}}(t) ~,\\
\label{eq:00000000C7}
&{\dot{\alpha}_{x,y}}(t) = - J\left[(1 + \gamma){\alpha_{0,z}}(t) - (1 - \gamma){\alpha_{z,0}}(t)\right] \nonumber\\
&+ 2{\Delta_{\mathcal{P}}}{\alpha_{x,x}}(t) - \left(2{\Delta_{\mathcal{T}}} + \kappa{\alpha_{z,0}}(t)\right){\alpha_{y,y}}(t) ~,\\
\label{eq:00000000C8}
&{\dot{\alpha}_{x,z}}(t) = - \left(2{\Delta_{\mathcal{T}}} + \kappa{\alpha_{z,0}}(t)\right){\alpha_{y,z}}(t) \nonumber\\
&+J(1 + \gamma){\alpha_{0,y}}(t) ~,
\end{align}
and
\begin{align}
\label{eq:00000000C9}
&{\dot{\alpha}_{y,0}}(t) = \left(2{\Delta_{\mathcal{T}}} + \kappa{\alpha_{z,0}}(t)\right){\alpha_{x,0}}(t) \nonumber\\
&- J(1 + \gamma){\alpha_{z,x}}(t) ~,\\
\label{eq:00000000C10}
&{\dot{\alpha}_{y,x}}(t) = - J\left[(1 + \gamma){\alpha_{z,0}}(t) - (1 - \gamma){\alpha_{0,z}}(t)\right] \nonumber\\
&- 2{\Delta_{\mathcal{P}}}{\alpha_{y,y}}(t) + \left(2{\Delta_{\mathcal{T}}} + \kappa{\alpha_{z,0}}(t)\right){\alpha_{x,x}}(t) ~, \\
\label{eq:00000000C11}
&{\dot{\alpha}_{y,y}}(t) = \left(2{\Delta_{\mathcal{T}}} + \kappa{\alpha_{z,0}}(t)\right){\alpha_{x,y}}(t) \nonumber\\
&+ 2{\Delta_{\mathcal{P}}}{\alpha_{y,x}}(t) ~,\\
\label{eq:00000000C12}
&{\dot{\alpha}_{y,z}}(t) = \left(2{\Delta_{\mathcal{T}}} + \kappa{\alpha_{z,0}}(t)\right){\alpha_{x,z}}(t) \nonumber\\
&- J(1 - \gamma){\alpha_{0,x}}(t) ~,
\end{align}
and
\begin{align}
\label{eq:00000000C13}
{\dot{\alpha}_{z,0}}(t) &= J\left[(1 + \gamma){\alpha_{y,x}}(t) - (1 - \gamma){\alpha_{x,y}}(t)\right] ~,\\
\label{eq:00000000C14}
{\dot{\alpha}_{z,x}}(t) &= J(1 + \gamma){\alpha_{y,0}}(t) - 2{\Delta_{\mathcal{P}}}{\alpha_{z,y}}(t) ~,\\
\label{eq:00000000C15}
{\dot{\alpha}_{z,y}}(t) &= - J(1 - \gamma){\alpha_{x,0}}(t) + 2{\Delta_{\mathcal{P}}}{\alpha_{z,x}}(t) ~,\\
\label{eq:00000000C16}
{\dot{\alpha}_{z,z}}(t) &= 0 ~.
\end{align}

These equations of motion admit analytical solution in the linear regime, corresponding to $\kappa = 0$. To obtain this solution, we consider the composite system initialized in the state ${\rho_{\mathcal{TP}}}(0) = |{0_{\mathcal{T}}}\rangle\langle{0_{\mathcal{T}}}|\otimes {Z^{-1}_{\mathcal{P}}}{e^{-\beta{H_{\mathcal{P}}}}}$, where ${Z_{\mathcal{P}}} = {\text{Tr}_{\mathcal{P}}}({e^{-\beta{H_{\mathcal{P}}}}})$ is the partition function of the probe qubit, and ${H_{\mathcal{P}}} = {\Delta_{\mathcal{P}}}{\sigma_z^{\mathcal{P}}}$ is its bare Hamiltonian. Here, $\beta = 1/({k_B}T)$, with $k_B$ denoting the Boltzmann constant, and $T$ the temperature. The initial state yields the boundary conditions ${\alpha_{0,0}}(0) = {\alpha_{z,0}}(0) = 1$, ${\alpha_{0,z}}(0) = {\alpha_{z,z}}(0) = -\text{tanh}(\beta{\Delta_{\mathcal{P}}})$, while all remaining coefficients ${\alpha_{j,l}}(0)$ vanish at time $t = 0$. Solving the resulting equations of motion, we obtain the coefficients $\{{\alpha_{0,j}}(t)\}_{j = 0,x,y,z}$ which determine the Bloch vector of the probe qubit's reduced state as follows
\begin{align}
\label{eq:00000000C17}
&{\alpha_{0,0}}(t) = 1 ~,\\
\label{eq:00000000C18}
&{\alpha_{0,x}}(t) = {\alpha_{0,y}}(t) = 0 ~, \\
\label{eq:00000000C19}
&{\alpha_{0,z}}(t) = -\text{tanh}(\beta{\Delta_{\mathcal{P}}}) + [1 + \text{tanh}(\beta{\Delta_{\mathcal{P}}})]\frac{{\sin^2}({\Omega_-}|J|t)}{\Omega_-^2} \nonumber\\
&- {\gamma^2}[1 - \text{tanh}(\beta{\Delta_{\mathcal{P}}})]\frac{{\sin^2}({\Omega_+}|J|t)}{\Omega_+^2} ~.
\end{align}
In turn, the coefficients $\{{\alpha_{x,j}}(t)\}_{j = 0,x,y,z}$ are given by
\begin{align}
\label{eq:00000000C20}
&{\alpha_{x,0}}(t) = {\alpha_{x,z}}(t) = 0 ~,\\
\label{eq:00000000C21}
&{\alpha_{x,x}}(t) = \frac{({\Delta_{\mathcal{T}}} - {\Delta_{\mathcal{P}}})}{J}[1 + \text{tanh}(\beta{\Delta_{\mathcal{P}}})]\frac{{\sin^2}({\Omega_-}|J|t)}{\Omega_-^2} \nonumber\\
&+ \frac{({\Delta_{\mathcal{T}}} + {\Delta_{\mathcal{P}}})}{J}{\gamma}[1 - \text{tanh}(\beta{\Delta_{\mathcal{P}}})]\frac{{\sin^2}({\Omega_+}|J|t)}{\Omega_+^2} ~,\\
\label{eq:00000000C22}
&{\alpha_{x,y}}(t) = \frac{J}{|J|}\left([1 + \text{tanh}(\beta{\Delta_{\mathcal{P}}})]\frac{\sin\left(2{\Omega_-}|J|t\right)}{2{\Omega_-}} \right.\nonumber\\
&\left. - \gamma[1 - \text{tanh}(\beta{\Delta_{\mathcal{P}}})]\frac{\sin\left(2{\Omega_+}|J|t\right)}{2{\Omega_+}}\right) ~.
\end{align}
Next, the coefficients $\{{\alpha_{y,j}}(t)\}_{j = 0,x,y,z}$ yields
\begin{align}
\label{eq:00000000C23}
&{\alpha_{y,0}}(t) = {\alpha_{y,z}}(t) = 0 ~,\\
\label{eq:00000000C24}
&{\alpha_{y,x}}(t) = - \frac{J}{|J|}\left([1 + \text{tanh}(\beta{\Delta_{\mathcal{P}}})]\frac{\sin\left(2{\Omega_-}|J|t\right)}{2{\Omega_-}} \right.\nonumber\\
&\left.+ \gamma[1 - \text{tanh}(\beta{\Delta_{\mathcal{P}}})]\frac{\sin\left(2{\Omega_+}|J|t\right)}{2{\Omega_+}}\right) ~,\\
\label{eq:00000000C25}
&{\alpha_{y,y}}(t) = \frac{({\Delta_{\mathcal{T}}} - {\Delta_{\mathcal{P}}})}{J}[1 + \text{tanh}(\beta{\Delta_{\mathcal{P}}})]\frac{{\sin^2}({\Omega_-}|J|t)}{\Omega_-^2} \nonumber\\
&- \frac{({\Delta_{\mathcal{T}}} + {\Delta_{\mathcal{P}}})}{J}{\gamma}[1 - \text{tanh}(\beta{\Delta_{\mathcal{P}}})]\frac{{\sin^2}({\Omega_+}|J|t)}{\Omega_+^2} ~.
\end{align}
Finally, the coefficients $\{{\alpha_{z,j}}(t)\}_{j = 0,x,y,z}$ related to the Bloch vector of the marginal state of the thermometer are given by
\begin{align}
\label{eq:00000000C26}
&{\alpha_{z,x}}(t) = {\alpha_{z,y}}(t) = 0 ~,\\
\label{eq:00000000C27}
&{\alpha_{z,0}}(t) = 1 - [1 + \text{tanh}(\beta{\Delta_{\mathcal{P}}})]\frac{{\sin^2}({\Omega_-}|J|t)}{{\Omega_-^2}} \nonumber\\
&- {\gamma^2}[1 - \text{tanh}(\beta{\Delta_{\mathcal{P}}})]\frac{{\sin^2}({\Omega_+}|J|t)}{{\Omega_+^2}} ~,\\
\label{eq:00000000C28}
&{\alpha_{z,z}}(t) = -\text{tanh}(\beta{\Delta_{\mathcal{P}}}) ~,
\end{align}
where we define the auxiliary parameters
\begin{equation}
\label{eq:00000000C29}
{\Omega_-} := \sqrt{1 + \frac{{({\Delta_{\mathcal{T}}} - {\Delta_{\mathcal{P}}})^2}}{J^2}} ~,
\end{equation}
and
\begin{equation}
\label{eq:00000000C30}
{\Omega_+} := \sqrt{{\gamma^2} + \frac{{({\Delta_{\mathcal{T}}} + {\Delta_{\mathcal{P}}})^2}}{J^2}} ~.
\end{equation}

%%%%%%%%%%%%%%%%%%%%%%%%%%%%%%%%%%
%%%%%%%%%%%%%%%%%%%%%%%%%%%%%%%%%%
%%%%%%%%%%%%---APPENDIX C.2---%%%%%%%%%%%%
%%%%%%%%%%%%%%%%%%%%%%%%%%%%%%%%%%
%%%%%%%%%%%%%%%%%%%%%%%%%%%%%%%%%%
%%%%%%%%%%%%%%%%%%%%%%%%%%%%%%%%%%

\subsection{Particular case}
\label{sec:0000000000C2}

In particular, by setting ${\Delta_{\mathcal{T}}} = {\Delta_{\mathcal{P}}} = \Delta$ and $\gamma = 0$, it is straightforward to prove that the previous set of coefficients recover the results addressed in Ref.~\cite{Deffner_2025} for a Gross-Pitaevskii nonlinearity. From now on, we restrict our analysis to the case $J > 0$ and $\Delta > 0$. In this setting, Eqs.~\eqref{eq:00000000C29} and~\eqref{eq:00000000C30} reduces to ${\Omega_-} = 1$ and ${\Omega_+} = 2\Delta/J$, respectively. The dynamics of the system is analytical solvable in the linear regime, and we have found the coefficients $\{{\alpha_{0,j}}(t)\}_{j = 0,x,y,z}$ as
\begin{align}
\label{eq:00000000C31}
{\alpha_{0,0}}(t) &= 1 ~, \\
\label{eq:00000000C32}
{\alpha_{0,x}}(t) &= {\alpha_{0,y}}(t) = 0 ~, \\
\label{eq:00000000C33}
{\alpha_{0,z}}(t) &= {\sin^2}(Jt) - {\cos^2}(Jt)\tanh(\beta\Delta) ~.
\end{align}
In turn, the coefficients $\{{\alpha_{x,j}}(t)\}_{j = 0,x,y,z}$ as
\begin{align}
\label{eq:00000000C34}
{\alpha_{x,0}}(t) &= {\alpha_{x,x}}(t) = {\alpha_{x,z}}(t) = 0 ~, \\
\label{eq:00000000C35}
{\alpha_{x,y}}(t) &= \frac{1}{2}\left(1 + \tanh(\beta\Delta)\right)\sin(2Jt) ~.
\end{align}
Next, the coefficients $\{{\alpha_{y,j}}(t)\}_{j = 0,x,y,z}$ can be cast as follows
\begin{align}
\label{eq:00000000C36}
{\alpha_{y,0}}(t) &= {\alpha_{y,y}}(t) = {\alpha_{y,z}}(t) = 0 ~, \\
\label{eq:00000000C37}
{\alpha_{y,x}}(t) &= - \frac{1}{2}\left(1 + \tanh(\beta\Delta)\right)\sin(2Jt) ~.
\end{align}
Finally, the coefficients $\{{\alpha_{z,j}}(t)\}_{j = 0,x,y,z}$ are given by
\begin{align}
\label{eq:00000000C38}
{\alpha_{z,0}}(t) &= {\cos^2}(Jt) - {\sin^2}(Jt)\tanh(\beta\Delta) ~, \\
\label{eq:00000000C39}
{\alpha_{z,x}}(t) &= {\alpha_{z,y}}(t) = 0 ~, \\
\label{eq:00000000C40}
{\alpha_{z,z}}(t) &= - \tanh(\beta\Delta) ~.
\end{align}
In this setting, the instantaneous state of the thermometer is given by
\begin{equation}
\label{eq:00000000C41}
{\rho_{\mathcal{T}}}(t) = \frac{1}{2}\left[{\mathbb{I}_{\mathcal{T}}} + \left({\cos^2}(Jt) - {\sin^2}(Jt)\tanh(\beta\Delta)\right){\sigma_z^{\mathcal{T}}}\right] ~,
\end{equation}
which defines a diagonal matrix regarding to the eigenbasis $\{|{0_{\mathcal{T}}}\rangle,|{1_{\mathcal{T}}}\rangle\}$ of the bare Hamiltonian of the thermometer. In the higher temperature regime, $\beta \rightarrow 0$, the reduced density matrix approaches ${\rho_{\mathcal{T}}}(t) \approx (1/2)\left({\mathbb{I}_{\mathcal{T}}} + {\cos^2}(Jt){\sigma_z^{\mathcal{T}}}\right)$. In the low temperature regime, the marginal state becomes ${\rho_{\mathcal{T}}}(t) \approx (1/2)\left({\mathbb{I}_{\mathcal{T}}} + {\cos}(2Jt){\sigma_z^{\mathcal{T}}}\right)$.

The trace speed is evaluated as follows
 \begin{equation}
 \label{eq:00000000C42}
{v^{\text{TS}}_{\text{QSL}}}(t) = \frac{J}{2}\left|\left(1 + \tanh(\beta\Delta)\right)\sin(2Jt)\right| ~,
 \end{equation}
 which in turn is a periodic function of the dimensionless parameter $Jt$, and vanishes whenever $t = n\pi/2J$, where $n \in \{0,1,\ldots\}$ is a positive integer. We note that the trace speed approaches ${v^{\text{TS}}_{\text{QSL}}}(t) \approx (J/2)|\sin(2Jt)|$ in the limit of higher temperatures with $\beta \rightarrow 0$, while it becomes ${v^{\text{TS}}_{\text{QSL}}}(t) \approx J|\sin(2Jt)|$ in the low temperature regime where $\beta \rightarrow \infty$. 
 
 Next, the geometric QSL based on the quantum Fisher information is ana\-ly\-ti\-cally evaluated as
\begin{equation}
\label{eq:00000000C43}
{v^{\text{QFI}}_{\text{QSL}}}(t) =  \sqrt{\frac{{J^2}\left(1 + \tanh(\beta\Delta)\right){\cos^2}(Jt)}{2 - \left(1 + \tanh(\beta\Delta)\right){\sin^2}(Jt)}} ~,
\end{equation}
which is a periodic function of the dimensionless parameter $Jt$. We observe that ${v^{\text{QFI}}_{\text{QSL}}}(t) = 0$ for $t = (2n + 1)\pi/2J$, with $n \in {\mathbb{Z}^+}$. On the one hand, for $\beta \rightarrow 0$, we have that ${v^{\text{QFI}}_{\text{QSL}}}(t) \approx \sqrt{{J^2}{\cos^2}(Jt)/\left(2 - {\sin^2}(Jt)\right)}$ in the limit of higher temperature. On the other hand, the geometric QSL approaches $ {v^{\text{QFI}}_{\text{QSL}}}(t) \approx J$ in the low temperature limit in which $\beta \rightarrow \infty$. 

Finally, the quantum Fisher information for temperature is given by
\begin{align}
\label{eq:00000000C44}
&{\mathcal{F}_{\beta\beta}}(t) = \nonumber\\
&\frac{{\Delta^2}{\text{sech}^4}(\beta\Delta){\sin^2}(Jt)}{\left(1 + \tanh(\beta\Delta)\right)\left(1 + {\cos^2}(Jt) - \text{tanh}(\beta\Delta){\sin^2}(Jt)\right)} ~.
 \end{align}
We note that ${\mathcal{F}_{\beta\beta}}(t) = 0$ for $t = n\pi/J$, while ${\mathcal{F}_{\beta\beta}}(t) = {\Delta^2}{\text{sech}^2}(\beta\Delta)$ for $t = (2n + 1)\pi/2J$, with $n \in {\mathbb{Z}^+}$. The QFI vanishes in the limit of higher temperatures, i.e, ${\mathcal{F}_{\beta\beta}}(t) \approx {\Delta^2}{\sin^2}(Jt)/\left(1 + {\cos^2}(Jt)\right)$ for $\beta \rightarrow 0$. In the low temperature regime, $\beta \rightarrow \infty$, one finds that ${\mathcal{F}_{\beta\beta}}(t) \approx 0$.

%%%%%%%%%%%%%%%%%%%%%%%%%%%%%%%%%%
%%%%%%%%%%%%%%%%%%%%%%%%%%%%%%%%%%
%%%%%%%%%%%%%%%%%%%%%%%%%%%%%%%%%%
%%%%%%%%%%%%---BIBLIOGRAPHY---%%%%%%%%%%%
%%%%%%%%%%%%%%%%%%%%%%%%%%%%%%%%%%
%%%%%%%%%%%%%%%%%%%%%%%%%%%%%%%%%%
%%%%%%%%%%%%%%%%%%%%%%%%%%%%%%%%%%

%\bibliography{bib_file.bib}


\end{document}